%% file: main.tex
\documentclass[sigconf,screen,nonacm]{acmart}
\usepackage{acmart-taps}

\AtBeginDocument{%
  }

\setcopyright{none}
\usepackage{multirow}
\usepackage{subcaption}

\usepackage{framed}
\usepackage{listings}

\usepackage{cprotect}
\ifdefined\cprotect\else\expandafter\newcommand\csname cprotect\endcsname[1][]{}\fi

\begin{document}

\title{Articulation Matters: Understanding How Prompt Refinement Support Shapes Human–AI Co-Creation}

\author{Jingzhu Chen}
\email{t0939702@u.nus.edu}
\orcid{0009-0006-4637-7956}
\affiliation{%
  \department{School of Computing}
  \institution{National University of Singapore}
  \city{Singapore}
  \country{Singapore}
}

\author{Peinuan Qin}
\email{e1322754@u.nus.edu}
\orcid{0000-0002-8737-8369}
\affiliation{%
  \department{School of Computing}
  \institution{National University of Singapore}
  \city{Singapore}
  \country{Singapore}
}

\author{Qi Liu}
\email{liu\_qi@zju.edu.cn}
\orcid{0000-0001-8784-7404}
\affiliation{%
  \department{School of Software Technology}
  \institution{Zhejiang University}
  \city{Ningbo}
  \state{Zhejiang}
  \country{China}
}

\author{Taoran Xie}
\email{tx239@cam.ac.uk}
\orcid{0009-0009-1613-9721}
\affiliation{%
  \department{Engineering Department}
  \institution{University of Cambridge}
  \city{Cambridge}
  \state{Cambridgeshire}
  \country{United Kingdom}
}

\author{Yi-Chieh Lee}
\email{yclee@nus.edu.sg}
\orcid{0000-0002-5484-6066}
\affiliation{%
  \institution{National University of Singapore}
  \city{Singapore}
  \country{Singapore}
}

\begin{abstract}

Constructing prompts that articulate creative intentions remains challenging in co-creation with generative AI. Existing work has used prompt refinements to translate human intentions into actionable instructions but has mainly evaluated them in distinct systems, making it difficult to compare their effects on co-creation. We compared two prompt-refinement approaches (the AI-completed optimizer and the AI-scaffolded optimizer) with a no-optimizer baseline in a between-subjects text-to-image study (N=66) with interviews. Results show that the AI-completed optimizer reduced workload but lowered ownership, while the AI-scaffolded optimizer yielded more visually diverse outcomes than the baseline and showed no significant ownership difference from it. Across conditions, participants who felt they had articulated their creative intentions more clearly reported a stronger sense of ownership. 
These findings suggest that intention articulation matters in human–AI image co-creation and highlight the importance of designing prompt support that guides elaboration with users’ continued involvement.
\end{abstract}



\maketitle

\input{SECTIONS/1-Introduction}
\input{SECTIONS/2-Related-Work}
\input{SECTIONS/3-Method}
\input{SECTIONS/4-Result}
\input{SECTIONS/5-Discussion}
\input{SECTIONS/6-Limitation-and-Future-Work}

\input{SECTIONS/7-Conclusion}

\begin{acks}
This research was supported by the Ministry of Education, Singapore, under Grant A-8002610-00-00.
\end{acks}

\bibliographystyle{ACM-Reference-Format}
\bibliography{SECTIONS/References}

\newpage

\appendix
\onecolumn

\cprotect[mm]\aptLtoX{\section{Instruction Prompts for Prompt Optimizers}
\label{app:prompt-optimizer-templates}
\begin{table*}[h!]
\caption{\textbf{Prompt Diagnosis Phase Template}. Assesses whether \texttt{[USER\_PROMPT]} needs further detail. When available, \texttt{[REFERENCE\_PROMPT]} contains details specified by a referenced image.}
\Description{Prompt-diagnosis instruction template that directs the optimizer to assess a user prompt without rewriting or executing it. Details supplied by a reference image are treated as already resolved. A sufficiently specific prompt produces a JSON response with the enhancement flag set to false; otherwise, the optimizer identifies up to four high-impact missing attributes and returns each attribute's identifier, verbatim source fragment, specific dimension, and reason in valid JSON.}
\label{tab:prompt-vagueness-diagnosis}
\centering
\small
\begin{tabular}{p{0.48\textwidth}p{0.48\textwidth}}
\toprule
\textbf{Role.} You assess whether a user prompt is sufficiently specific. Do not rewrite or execute it. Treat details in \texttt{[REFERENCE\_PROMPT]} as already resolved; do not report them as missing.\newline\newline
\textbf{Steps:}\newline\newline
(1) Assess whether \texttt{[USER\_PROMPT]} is sufficiently specific and actionable. A prompt is complete when its subject, intended action, and key parameters are explicit, and additional detail would not materially change the requested outcome. If the prompt is complete, return: \texttt{\{"need\_enhancement": false\}}\newline\newline
(2) Otherwise, identify up to four underspecified dimensions. Each dimension must represent one---and only one---missing attribute. Quote the relevant text verbatim from \texttt{[USER\_PROMPT]}; do not group multiple missing attributes into one dimension. Prioritize dimensions whose absence would most affect the outcome. Return:
&
\texttt{\{}\newline
\texttt{\quad "need\_enhancement": true,}\newline
\texttt{\quad "dimensions": [}\newline
\texttt{\quad\quad \{}\newline
\texttt{\quad\quad\quad "id": "d1",}\newline
\texttt{\quad\quad\quad "text": "<verbatim fragment>",}\newline
\texttt{\quad\quad\quad "specific\_dimension": "<missing attribute>",}\newline
\texttt{\quad\quad\quad "reason": "<why it is needed>"}\newline
\texttt{\quad\quad \}}\newline
\texttt{\quad ]}\newline
\texttt{\}}\newline\newline
Return valid JSON only. \\
\bottomrule
\end{tabular}
\end{table*}

\begin{table*}[h!]
\caption{\textbf{AI-completed Prompt Optimizer Suggestion Phase Template}. Transforms underspecified dimensions in \texttt{[USER\_PROMPT]} into concrete refinements. \texttt{[DIMENSIONS]} is the diagnosis output from Table~\ref{tab:prompt-vagueness-diagnosis}.}
\Description{AI-completed suggestion template that turns the dimensions identified during diagnosis into concrete prompt refinements. It instructs the optimizer to preserve the user's expressed content and intent, add one actionable refinement per dimension, and avoid unrelated changes. The required JSON output contains annotated and clean optimized prompts plus a refinements list recording each dimension identifier, original text, refined text, added parameters, and rationale.}
\label{tab:prompt-optimization}
\centering
\small
\begin{tabular}{p{0.48\textwidth}p{0.48\textwidth}}
\toprule
\textbf{Role.} You are a prompt precision enhancement expert. Given an original prompt and pre-identified vague dimensions, add concrete refinements that resolve each dimension. Do not execute the requested task, answer the prompt, or interact with the user.\newline\newline
\textbf{Instructions:}\newline\newline
(1) Preserve the clearly expressed content and core intent of \texttt{[USER\_PROMPT]}. For each supplied dimension, add one specific and actionable refinement that corresponds to exactly one \texttt{dimension\_id}. Do not introduce unrelated changes or unnecessary constraints.\newline\newline
(2) Construct two versions of the prompt: an annotated version and a clean version. In both, place the original prompt on the first line and add one line per dimension as \texttt{specific\_dimension: refined\_value}. Mark each added line in the annotated version as \texttt{[[specific\_dimension: refined\_value|dimension\_id]]}.\newline\newline
Return valid JSON only:
&
\texttt{\{}\newline
\texttt{\quad "annotated\_optimized\_prompt":}\newline
\texttt{\quad\quad "<original prompt>\textbackslash n[[<specific\_dimension>: <refined value>|d1]]",}\newline
\texttt{\quad "final\_optimized\_prompt":}\newline
\texttt{\quad\quad "<original prompt>\textbackslash n<specific\_dimension>: <refined value>",}\newline
\texttt{\quad "refinements": [\{}\newline
\texttt{\quad\quad "dimension\_id": "d1",}\newline
\texttt{\quad\quad "original\_text": "<vague fragment from the original prompt>",}\newline
\texttt{\quad\quad "refined\_text": "<specific\_dimension>: <refined value>",}\newline
\texttt{\quad\quad "added\_parameters": [}\newline
\texttt{\quad\quad\quad "<parameter, standard, example, or constraint>"],}\newline
\texttt{\quad\quad "reason": "<how this refinement resolves the ambiguity>"}\newline
\texttt{\quad \}]}\newline
\texttt{\}} \\
\bottomrule
\end{tabular}
\end{table*}

\begin{table*}[h!]
\caption{\textbf{AI-scaffolded Prompt Optimizer Suggestion Phase Template}. Transforms underspecified dimensions in \texttt{[USER\_PROMPT]} into clarification questions and a fillable prompt template. \texttt{[DIMENSIONS]} is the diagnosis output from Table~\ref{tab:prompt-vagueness-diagnosis}.}
\Description{AI-scaffolded suggestion template that converts each underspecified dimension into one focused clarification question, three distinct preset answers, and a blank custom option. It preserves the original prompt and constructs clean and annotated templates with one placeholder per question. The required JSON records each dimension, its question and options, the custom-entry field, and an explanation of how the answer would resolve the ambiguity.} 
\label{tab:prompt-clarification}
\centering
\small
\begin{tabular}{p{0.48\textwidth}p{0.48\textwidth}}
\toprule
\textbf{Role.} You are a prompt clarification question designer. Given an original prompt and pre-identified vague dimensions, generate one clarification question per dimension and a structured prompt template. Do not answer the questions, select values, rewrite the original prompt, or execute the requested task.\newline\newline
\textbf{Instructions:}\newline\newline
(1) For each dimension, generate one focused question, three concrete and mutually distinct answer options, and one blank custom option.\newline\newline
(2) Preserve the clearly expressed content of \texttt{[USER\_PROMPT]}. Construct a template with the original prompt on the first line and one additional line per dimension in the form \texttt{specific\_dimension: \{dimension\_id\}}. Each placeholder must correspond to exactly one question.\newline\newline
Return valid JSON only:
&
\texttt{\{}\newline
\texttt{\quad "optimized\_prompt\_template":}\newline
\texttt{\quad\quad "<original prompt>\textbackslash n<specific\_dimension>: \{d1\}",}\newline
\texttt{\quad "annotated\_optimized\_prompt\_template":}\newline
\texttt{\quad\quad "<original prompt>\textbackslash n[[<specific\_dimension>: \{d1\}|d1]]",}\newline
\texttt{\quad "questions": [\{}\newline
\texttt{\quad\quad "dimension\_id": "d1",}\newline
\texttt{\quad\quad "specific\_dimension": "<missing attribute>",}\newline
\texttt{\quad\quad "question": "<clarification question>",}\newline
\texttt{\quad\quad "option\_1": "<concrete option A>",}\newline
\texttt{\quad\quad "option\_2": "<concrete option B>",}\newline
\texttt{\quad\quad "option\_3": "<concrete option C>",}\newline
\texttt{\quad\quad "custom\_option": \{}\newline
\texttt{\quad\quad\quad "label": "Other --- specify your own", "value": ""}\newline
\texttt{\quad\quad \},}\newline
\texttt{\quad\quad "reason": "<how this answer resolves the ambiguity>"}\newline
\texttt{\quad \}]}\newline
\texttt{\}} \\
\bottomrule
\end{tabular}
\end{table*}

\begin{table*}[h!]
\caption{\textbf{Live-edit Diagnosis and Intervention Template}. Diagnoses \texttt{[ADDED\_FRAGMENT]} using \texttt{[FULL\_PROMPT]} as read-only context; the backend filters handled dimensions and processes at most one remaining dimension per edit.}
\Description{A prompt template and selection rules specify when a live edit triggers an intervention. The diagnosis checks only the edited fragment and uses the full prompt as read-only context. If the fragment is specific enough, the response sets need_enhancement to false. Otherwise, the response lists up to four missing attributes, each with an identifier, verbatim fragment, dimension type, specific attribute, and reason. The system filters out dimensions already handled during initial refinement or live editing, then selects the first remaining candidate, if any.}
\label{tab:live-edit-diagnosis}
\centering
\small
\begin{tabular}{p{0.48\textwidth}p{0.48\textwidth}}
\toprule
\textbf{Role.} Identify vague dimensions only within \texttt{[ADDED\_FRAGMENT]}. Use \texttt{[FULL\_PROMPT]} as read-only context. Do not rewrite or execute the prompt.\newline\newline
\textbf{Diagnosis.} If the added fragment is sufficiently specific, return \texttt{\{"need\_enhancement": false\}}. Otherwise, identify up to four distinct missing attributes. Each dimension must be atomic, and its \texttt{text} must quote the fragment verbatim. Return valid JSON only:\newline\newline
\textbf{Backend selection.} The backend filters candidates by normalized \texttt{specific\_dimension}, matching against dimensions already handled in the initial optimization or scaffold, or accepted, answered, or dismissed during live-edit. It then selects the first remaining candidate in the model's returned order.
&
\texttt{\{}\newline
\texttt{\quad "need\_enhancement": true,}\newline
\texttt{\quad "dimensions": [}\newline
\texttt{\quad\quad \{}\newline
\texttt{\quad\quad\quad "id": "d1",}\newline
\texttt{\quad\quad\quad "text": "<verbatim fragment>",}\newline
\texttt{\quad\quad\quad "dimension\_type": "<type>",}\newline
\texttt{\quad\quad\quad "specific\_dimension": "<missing attribute>",}\newline
\texttt{\quad\quad\quad "reason": "<why it is needed>"}\newline
\texttt{\quad\quad \}}\newline
\texttt{\quad ]}\newline
\texttt{\}} \\
\bottomrule
\end{tabular}
\end{table*}

\section{Treatment-fidelity Check}
\label{app:treatment-fidelity}

\begin{table}[h!]
\caption{Optimizer use by condition. Values are participant-level $M$ ($SD$).}
\label{tab:optimizer-results}
\centering
\footnotesize
\setlength{\tabcolsep}{12pt}
\renewcommand{\arraystretch}{1.14}
\begin{tabular}{lcc}
\toprule
& \textbf{Usage rate} & \textbf{Invocations} \\
\midrule
AI-completed & 74.1\% (23.0\%) & 8.68 (3.33) \\
AI-scaffolded & 73.0\% (22.8\%) & 8.64 (3.22) \\
\midrule
Mann--Whitney $U$ & 249.00 & 248.50 \\
$p$ & .878 & .887 \\
\bottomrule
\multicolumn{3}{@{}p{0.6\linewidth}@{}}{\textit{Note.} Mann--Whitney $U$ tests were selected because normality was not met for one condition in each outcome. No result was statistically significant.} \\
\end{tabular}
\Description{Comparison of optimizer use in the two AI-supported conditions. Mean participant-level usage rates are 74.1 percent in AI-completed and 73.0 percent in AI-scaffolded; mean invocation counts are 8.68 and 8.64 respectively. Mann-Whitney U tests find no significant condition difference for usage rate, with p equal to .878, or invocation count, with p equal to .887.}
\end{table}

\section{Surveys}
\label{app:surveys}

\subsection{Perceived Articulation Effectiveness}
\begin{itemize}
  \item I could express my intention clearly to the GenAI using the tool.
    \item The GenAI can understand my intention well.
    \item Using this tool, I feel my communication with GenAI is effective.
    \item GenAI fails to understand my intention (R).
\end{itemize}

\subsection{NASA-TLX}
\begin{itemize}
     \item Mental Demand: How much mental and perceptual activity was required? Was the task easy or demanding, simple or complex, exacting or forgiving?
    \item Effort: How hard did you have to work mentally to accomplish your level of performance?
    \item Frustration Level: How insecure, discouraged, irritated, stressed, and annoyed were you?
\end{itemize}

\subsection{Control}
\begin{itemize}
     \item It felt like I was in control of the design during the task.
    \item I feel that the AI system is like an agent, simply explaining my thoughts.
    \item I felt like the AI system was acting as a tool which I could control.
\end{itemize}

\subsection{Ownership}
\begin{itemize}
    \item I feel like I am the author of the design outcome.
    \item I am the main contributor to the design.
    \item I have made substantial contributions to the content of the result.
\end{itemize}

\section{Task Instructions}
\label{app:task-instruction}

\begin{table}[h!]
\caption{Main Task Instructions.}
\label{tab:main-task-instructions}
\centering
\small
\begin{tabular}{|p{0.92\linewidth}|}
\hline
\textbf{Task Instruction}\newline
Your task is to create images for the given task (see below) using the provided tools.\newline\newline
\textbf{Task description:}\newline
Topic: \textbf{Ideal Cabin}\newline
Use the provided tools to create images that bring your ideal cabin to life.\newline\newline
\textbf{Exterior:}\newline
\quad\textbullet~\textbf{Front exterior} --- What will the cabin look like from the outside? What is the surrounding environment? Are there any other facilities nearby, like paths, gardens, or decks?\newline
\quad\textbullet~\textbf{Backyard} --- What does the back of the cabin look like? Is there a patio, fire pit, hammock area, or garden space?\newline\newline
\textbf{Interior:}\newline
\quad\textbullet~\textbf{Bedroom} --- What's the layout, lighting, and mood you want?\newline
\quad\textbullet~\textbf{Study room} --- What kind of workspace, storage, and atmosphere fits how you'd use it?\newline
\quad\textbullet~\textbf{Living room} --- What's the seating, focal point, and overall vibe?\newline
\quad\textbullet~\textbf{Dining room} --- What's the table setting, lighting, and connection to other spaces?\newline
\quad\textbullet~\textbf{Kitchen} --- What's the countertop and cabinet style? Is there an island or breakfast bar?\newline
\quad\textbullet~\textbf{Balcony} --- What view do you see, and how is the space furnished?\newline\newline
That's \textbf{8 angles in total} (2 exterior + 6 interior).\newline\newline
\textbf{Choose 5 of the 8 angles.} You can create and work in only 5 conversational sessions, so select the 5 angles that interest you most before generating images.\newline\newline
For each chosen room/angle, feel free to also think about materials, colors, and any personal touches that make it feel like \emph{your} ideal cabin.\newline\newline
You're welcome to explore different styles or layouts, and if a generated image isn't quite what you imagined, feel free to \textbf{keep adjusting or regenerating} until you're happy with it.\newline\newline
After generation, select \textbf{5 images} (covering 5 of the 8 angles above) to fully capture your ideal cabin.\newline\newline
\textbf{Time Limit:} You'll have up to \textbf{50 minutes} to finish this task. \\
\hline
\end{tabular}
\Description{The instructions describe the participant task, Design your Ideal Cabin. Participants choose five of eight creative angles before generating images. The angles are front exterior, backyard, bedroom, study room, living room, dining room, kitchen, and balcony. Each angle comes with optional design questions. Participants can adjust or regenerate images and then select one image for each of the five chosen angles. The task has a 50-minute time limit.}
\end{table}

\section{Coding for Rendering Media}
\label{app:rendering-media}

To account for broad differences in realized visual appearance, we coded the final selected images as either \textit{photorealistic} or \textit{illustrative}, allowing us to capture the primary visual distinction in the dataset while avoiding the severe class imbalance associated with more fine-grained rendering-medium categories.
Two researchers independently coded a 25\% subset of the images, yielding a nominal Krippendorff's $\alpha$ of 0.814. After resolving all disagreements through discussion, they finalized the coding scheme, which one researcher then applied to the remaining images.
The final coding results are described in Table~\ref{tab:rendering-medium-by-condition}.

\begin{table}[h!]
\caption{Distribution of rendering-medium codes across conditions. Values are numbers of selected images, with within-condition percentages shown in parentheses.}
\label{tab:rendering-medium-by-condition}
\centering
\footnotesize
\setlength{\tabcolsep}{10pt}
\renewcommand{\arraystretch}{1.16}
\begin{tabular}{lrrr}
  \toprule
  Condition & Photorealistic & Illustrative & Total \\
  & $n$ (\%) & $n$ (\%) & $N$ \\
  \midrule
  Baseline & $69$ ($62.7\%$) & $41$ ($37.3\%$) & $110$ \\
  AI-completed & $70$ ($63.6\%$) & $40$ ($36.4\%$) & $110$ \\
  AI-scaffolded & $74$ ($67.3\%$) & $36$ ($32.7\%$) & $110$ \\
  \midrule
  Total & $213$ ($64.5\%$) & $117$ ($35.5\%$) & $330$ \\
  \bottomrule
\end{tabular}
\Description{A four-column table compares photorealistic and illustrative images across the three conditions. Each condition contributed 110 selected images. Baseline had 69 photorealistic and 41 illustrative images, AI-completed had 70 and 40, and AI-scaffolded had 74 and 36. Across all 330 images, 213 were photorealistic (64.5 percent) and 117 were illustrative (35.5 percent).}
\end{table}

\section{Primary Action Selection Procedure}
\label{app:primary-action-selection}

Each prompt turn could receive multiple action codes because a single prompt may express several intentions. We therefore derived a single final primary action to represent the dominant action of each turn. The primary action was selected according to the following ordered rules.

\begin{enumerate}
    \item \textbf{New-scene rule.} If \texttt{INIT} was the only structural action among \texttt{INIT}, \texttt{RECONCEIVE}, and \texttt{REPLACE}, \texttt{INIT} was selected. The prompt could also include nonstructural codes. This rule captures prompts whose dominant purpose was to establish a new scene or image goal while also specifying objects, composition, or visual attributes.
    \item \textbf{Whole-scene redirection rule.} If \texttt{RECONCEIVE} was the only structural action, \texttt{RECONCEIVE} was selected. This rule captures prompts that redirected the overall scene, function, or design concept.
    \item \textbf{Explicit-substitution rule.} If \texttt{REPLACE} was the only structural action, \texttt{REPLACE} was selected. This rule captures prompts that explicitly substituted one element for another, even when the prompt also involved changes to attributes or composition.
    \item \textbf{Main-action rule.} Identify the main independent request in the original prompt. Its action is primary. Actions expressed as supporting details, means, purposes, exceptions, or constraints are secondary.
\end{enumerate}

\section{Statistical Summary}
\label{app:statistical-summary}

\begin{table}[h!]
\caption{Quantitative outcomes by condition. Participant-level values are $M$ ($SD$). $\dagger\, .05 \leq p < .06$, $^{*}p<.05$, $^{**}p<.01$.}
\label{tab:quantitative-results}
\centering
\scriptsize
\setlength{\tabcolsep}{3.5pt}
\renewcommand{\arraystretch}{1.12}
\begin{tabular}{@{}lccclcll@{}}
    \toprule
    \textbf{Measure} & \textbf{Baseline} & \textbf{AI-completed} & \textbf{AI-scaffolded} & \multicolumn{4}{c}{\textbf{Statistical Test}} \\
    \cmidrule(lr){5-8}
     & $M$ ($SD$) & $M$ ($SD$) & $M$ ($SD$) & \textbf{Test} & \textbf{Statistic} & \textbf{$p$} & \textbf{Effect size / post hoc} \\
    \midrule
    \multicolumn{8}{@{}l}{\textbf{\textit{RQ1: Co-creation perceptions}}} \\
    Workload & 3.52 (0.98) & 2.74 (1.06) & 3.03 (0.87) & one-way ANOVA & $F(2,63)=3.54$ & $.035^{*}$ & $\eta^2=.10$; B$>$C$^{*}$ \\
    Articulation effectiveness & 5.72 (0.79) & 5.74 (0.74) & 5.65 (0.90) & Kruskal--Wallis & $H(2)=0.01$ & $.997$ & $\epsilon^2=.00$; -- \\
    Sense of control & 5.83 (0.97) & 5.50 (1.37) & 5.76 (0.81) & Kruskal--Wallis & $H(2)=0.30$ & $.862$ & $\epsilon^2=.00$; -- \\
    Ownership & 5.71 (0.96) & 4.91 (1.00) & 5.52 (1.01) & Kruskal--Wallis & $H(2)=8.43$ & $.015^{*}$ & $\epsilon^2=.10$; B$>$C$^{*}$ \\
    \midrule
    \multicolumn{8}{@{}l}{\textbf{\textit{RQ2: Interaction behaviors}}} \\
    Average number of turns per session & 3.28 (1.52) & 2.45 (0.80) & 2.56 (1.08) & Welch ANOVA & $F(2,39.60)=2.55$ & $.091$ & $\eta^2=.09$; -- \\
    Sessions with $\geq 7$ turns & 0.59 (0.91) & 0.00 (0.00) & 0.09 (0.29) & Kruskal--Wallis & $H(2)=12.50$ & $.002^{**}$ & $\epsilon^2=.17$; B$>$C$^{**}$, B$>$S$^{*}$ \\
    Average words edited per turn & 28.50 (17.28) & 32.13 (15.38) & 31.06 (16.71) & Kruskal--Wallis & $H(2)=1.01$ & $.605$ & $\epsilon^2=.00$; -- \\
    Average prompt-writing time per turn (s) & 59.78 (35.16) & 62.04 (24.36) & 81.44 (37.95) & Kruskal--Wallis & $H(2)=5.17$ & $.076$ & $\epsilon^2=.05$; -- \\
    \midrule
    \multicolumn{8}{@{}l}{\textbf{\textit{RQ3: Creative space of co-creation outcomes}}} \\
    Creative originality & 0.161 (0.036) & 0.167 (0.042) & 0.197 (0.037) & Permutation KW & $H(2)=10.29$ & $.049^{*}$ & $\epsilon^2=.13$; B$<$S$^{\dagger}$ \\
    \multirow{3}{*}{Creative diversity$^{a}$}
    & \multirow{3}{*}{0.205}
    & \multirow{3}{*}{0.222}
    & \multirow{3}{*}{0.261}
    & \multirow{3}{*}{Label permutation}
    & $\Delta M_{\mathrm{B-C}}=-.017$
    & $1.000$
    & 10,000 permutations \\
    & & & & & $\Delta M_{\mathrm{B-S}}=-.056$
    & $.028^{*}$
    & B$<$S$^{*}$ \\
    & & & & & $\Delta M_{\mathrm{C-S}}=-.039$
    & $.235$
    & \\
    \bottomrule
\end{tabular}
\Description{A statistical summary compares ten outcomes across Baseline, AI-completed, and AI-scaffolded. AI-completed has significantly lower workload and ownership than Baseline, and both optimizer conditions have significantly fewer sessions reaching seven or more turns. Articulation effectiveness, sense of control, average turns, words edited per turn, and prompt-writing time per turn show no significant condition differences. Creative originality differs in the overall test (p equals .049), with the AI-scaffolded versus Baseline comparison at adjusted p equals .053. AI-scaffolded has significantly higher creative diversity than Baseline (adjusted p equals .028). The table gives condition means, standard deviations where applicable, test statistics, effect sizes, and pairwise results.}
\begin{flushleft}
\footnotesize\textit{Note.} B=Baseline; C=AI-completed; S=AI-scaffolded. $^{a}$Diversity is the equal-session mean across eight creative-angle sessions per condition, so an SD is not applicable.
\end{flushleft}
\end{table}

\begin{table}[h!]
\caption{Behavioral editing measures and their associations with ownership.}
\label{tab:behavioral-editing-measures}
\centering
\small
\setlength{\tabcolsep}{6pt}
\begin{tabular}{@{}p{0.28\linewidth}ccccc@{}}
\toprule
\textbf{Behavioral measure}
& \textbf{AI-completed}
& \textbf{AI-scaffolded}
& \textbf{\shortstack{Between-condition\\$p$}}
& \textbf{\shortstack{Correlation with\\ownership ($\rho$)}}
& \textbf{$p$} \\
\midrule
Average words edited beyond original input per turn
& 5.97 (7.52)
& 4.92 (6.13)
& .787
& $-.247$
& .111 \\
Custom-input rate (\%)
& N/A
& 19.97 (20.36)
& N/A
& $-.090$
& .690 \\
\bottomrule
\end{tabular}
\Description{A table summarizes two exploratory editing measures and their correlations with ownership. Participants edited an average of 5.97 words beyond their original input per turn in AI-completed and 4.92 in AI-scaffolded (p equals .787). In AI-scaffolded, participants provided free-text answers in an average of 19.97 percent of optimizer invocations. The ownership correlations are minus .247 for words edited after controlling for condition (p equals .111) and minus .090 for custom-input rate within AI-scaffolded (p equals .690).}
\begin{flushleft}
\footnotesize\textit{Note.} The between-condition $p$ value was obtained using a
two-sided Mann--Whitney $U$ test. For average words edited beyond
original input, $\rho$ is a partial Spearman correlation controlling
for condition. For custom-input rate, $\rho$ is a Spearman correlation calculated
within the AI-scaffolded condition.
\end{flushleft}
\end{table}}{\section{Instruction Prompts for Prompt Optimizers}
\label{app:prompt-optimizer-templates}

\noindent\begin{minipage}{\linewidth}
\captionof{table}{\textbf{Prompt Diagnosis Phase Template}. Assesses whether
\texttt{[USER\_PROMPT]} needs further detail. When available,
\texttt{[REFERENCE\_PROMPT]} contains details specified by a referenced image.}
\label{tab:prompt-vagueness-diagnosis}
\Description{Prompt-diagnosis instruction template that directs the optimizer to assess a user prompt without rewriting or executing it. Details supplied by a reference image are treated as already resolved. A sufficiently specific prompt produces a JSON response with the enhancement flag set to false; otherwise, the optimizer identifies up to four high-impact missing attributes and returns each attribute's identifier, verbatim source fragment, specific dimension, and reason in valid JSON.}
\par\nointerlineskip\hrule height .45pt\relax
\par\addvspace{4pt}
\noindent\begin{minipage}[t]{.484\linewidth}
\hrule height 0pt width 0pt\relax
\small\raggedright\setlength{\parskip}{2pt}
\textbf{Role.} You assess whether a user prompt is sufficiently specific. Do not rewrite or
execute it. Treat details in \texttt{[REFERENCE\_PROMPT]} as already resolved;
do not report them as missing.

\textbf{Steps:}

(1) Assess whether \texttt{[USER\_PROMPT]} is sufficiently specific and
    actionable. A prompt is complete when its subject, intended action, and key
    parameters are explicit, and additional detail would not materially change
    the requested outcome. If the prompt is complete, return:
    \texttt{\{"need\_enhancement": false\}}

(2) Otherwise, identify up to four underspecified dimensions. Each
    dimension must represent one---and only one---missing attribute. Quote the
    relevant text verbatim from \texttt{[USER\_PROMPT]}; do not group multiple
    missing attributes into one dimension. Prioritize dimensions whose absence
    would most affect the outcome. Return:
\end{minipage}\hfill
\begin{minipage}[t]{.49\linewidth}
\hrule height 0pt width 0pt\relax

\begin{lstlisting}
{
  "need_enhancement": true,
  "dimensions": [
    {
      "id": "d1",
      "text": "<verbatim fragment>",
      "specific_dimension": "<missing attribute>",
      "reason": "<why it is needed>"
    }
  ]
}
\end{lstlisting}
\par\addvspace{4pt}
{\small Return valid JSON only.\par}
\end{minipage}
\par\addvspace{4pt}
\nointerlineskip\hrule height .45pt\relax
\end{minipage}\par
\addvspace{10pt}

\noindent\begin{minipage}{\linewidth}
\captionof{table}{\textbf{AI-completed Prompt Optimizer Suggestion Phase Template}.
Transforms underspecified dimensions in \texttt{[USER\_PROMPT]} into concrete
refinements. \texttt{[DIMENSIONS]} is the diagnosis output from
Table~\ref{tab:prompt-vagueness-diagnosis}.}
\label{tab:prompt-optimization}
\Description{AI-completed suggestion template that turns the dimensions identified during diagnosis into concrete prompt refinements. It instructs the optimizer to preserve the user's expressed content and intent, add one actionable refinement per dimension, and avoid unrelated changes. The required JSON output contains annotated and clean optimized prompts plus a refinements list recording each dimension identifier, original text, refined text, added parameters, and rationale.}
\par\nointerlineskip\hrule height .45pt\relax
\par\addvspace{4pt}
\noindent\begin{minipage}[t]{.484\linewidth}
\hrule height 0pt width 0pt\relax
\small\raggedright\setlength{\parskip}{2pt}
\textbf{Role.} You are a prompt precision enhancement expert. Given an original prompt and
pre-identified vague dimensions, add concrete refinements that resolve each
dimension. Do not execute the requested task, answer the prompt, or interact
with the user.

\textbf{Instructions:}

(1) Preserve the clearly expressed content and core intent of
    \texttt{[USER\_PROMPT]}. For each supplied dimension, add one specific and
    actionable refinement that corresponds to exactly one \texttt{dimension\_id}.
    Do not introduce unrelated changes or unnecessary constraints.

(2) Construct two versions of the prompt: an annotated version and a clean
    version. In both, place the original prompt on the first line and add one line
    per dimension as \texttt{specific\_dimension: refined\_value}. Mark each added
    line in the annotated version as
    \texttt{[[specific\_dimension: refined\_value|dimension\_id]]}.

Return valid JSON only:
\end{minipage}\hfill
\begin{minipage}[t]{.49\linewidth}
\hrule height 0pt width 0pt\relax

\begin{lstlisting}
{
  "annotated_optimized_prompt":
    "<original prompt>\n[[<specific_dimension>: <refined value>|d1]]",
  "final_optimized_prompt":
    "<original prompt>\n<specific_dimension>: <refined value>",
  "refinements": [{
    "dimension_id": "d1",
    "original_text": "<vague fragment from the original prompt>",
    "refined_text": "<specific_dimension>: <refined value>",
    "added_parameters": [
      "<parameter, standard, example, or constraint>"],
    "reason": "<how this refinement resolves the ambiguity>"
  }]
}
\end{lstlisting}
\end{minipage}
\par\addvspace{4pt}
\nointerlineskip\hrule height .45pt\relax
\end{minipage}\par
\addvspace{10pt}

\noindent\begin{minipage}{\linewidth}
\captionof{table}{\textbf{AI-scaffolded Prompt Optimizer Suggestion Phase Template}.
Transforms underspecified dimensions in \texttt{[USER\_PROMPT]} into clarification
questions and a fillable prompt template. \texttt{[DIMENSIONS]} is the diagnosis
output from Table~\ref{tab:prompt-vagueness-diagnosis}.}
\label{tab:prompt-clarification}
\Description{AI-scaffolded suggestion template that converts each underspecified dimension into one focused clarification question, three distinct preset answers, and a blank custom option. It preserves the original prompt and constructs clean and annotated templates with one placeholder per question. The required JSON records each dimension, its question and options, the custom-entry field, and an explanation of how the answer would resolve the ambiguity.}
\par\nointerlineskip\hrule height .45pt\relax
\par\addvspace{4pt}
\noindent\begin{minipage}[t]{.484\linewidth}
\hrule height 0pt width 0pt\relax
\small\raggedright\setlength{\parskip}{2pt}
\textbf{Role.} You are a prompt clarification question designer. Given an original prompt and
pre-identified vague dimensions, generate one clarification question per
dimension and a structured prompt template. Do not answer the questions, select
values, rewrite the original prompt, or execute the requested task.

\textbf{Instructions:}

(1) For each dimension, generate one focused question, three concrete and
    mutually distinct answer options, and one blank custom option.

(2) Preserve the clearly expressed content of \texttt{[USER\_PROMPT]}.
    Construct a template with the original prompt on the first line and one
    additional line per dimension in the form
    \texttt{specific\_dimension: \{dimension\_id\}}. Each placeholder must
    correspond to exactly one question.

Return valid JSON only:
\end{minipage}\hfill
\begin{minipage}[t]{.49\linewidth}
\hrule height 0pt width 0pt\relax

\begin{lstlisting}
{
  "optimized_prompt_template":
    "<original prompt>\n<specific_dimension>: {d1}",
  "annotated_optimized_prompt_template":
    "<original prompt>\n[[<specific_dimension>: {d1}|d1]]",
  "questions": [{
    "dimension_id": "d1",
    "specific_dimension": "<missing attribute>",
    "question": "<clarification question>",
    "option_1": "<concrete option A>",
    "option_2": "<concrete option B>",
    "option_3": "<concrete option C>",
    "custom_option": {
      "label": "Other --- specify your own", "value": ""
    },
    "reason": "<how this answer resolves the ambiguity>"
  }]
}
\end{lstlisting}
\end{minipage}
\par\addvspace{4pt}
\nointerlineskip\hrule height .45pt\relax
\end{minipage}\par

\newpage

\noindent\begin{minipage}{\linewidth}
\captionof{table}{\textbf{Live-edit Diagnosis and Intervention Template}.
Diagnoses \texttt{[ADDED\_FRAGMENT]} using \texttt{[FULL\_PROMPT]} as
read-only context; the backend filters handled dimensions and processes at
most one remaining dimension per edit.}
\label{tab:live-edit-diagnosis}
\Description{A prompt template and selection rules specify when a live edit triggers an intervention. The diagnosis checks only the edited fragment and uses the full prompt as read-only context. If the fragment is specific enough, the response sets need_enhancement to false. Otherwise, the response lists up to four missing attributes, each with an identifier, verbatim fragment, dimension type, specific attribute, and reason. The system filters out dimensions already handled during initial refinement or live editing, then selects the first remaining candidate, if any.}
\par\nointerlineskip\hrule height .45pt\relax
\par\addvspace{4pt}
\noindent\begin{minipage}[t]{.484\linewidth}
\hrule height 0pt width 0pt\relax
\small\raggedright\setlength{\parskip}{2pt}
\textbf{Role.} Identify vague dimensions only within \texttt{[ADDED\_FRAGMENT]}. Use
\texttt{[FULL\_PROMPT]} as read-only context. Do not rewrite or execute the
prompt.

\textbf{Diagnosis.} If the added fragment is sufficiently specific, return
\texttt{\{"need\_enhancement": false\}}. Otherwise, identify up to four
distinct missing attributes. Each dimension must be atomic, and its
\texttt{text} must quote the fragment verbatim. Return valid JSON only:

\textbf{Backend selection.} The backend filters candidates by normalized \texttt{specific\_dimension},
matching against dimensions already handled in the initial optimization or
scaffold, or accepted, answered, or dismissed during live-edit. It then
selects the first remaining candidate in the model's returned order.
\end{minipage}\hfill
\begin{minipage}[t]{.49\linewidth}
\hrule height 0pt width 0pt\relax

\begin{lstlisting}
{
  "need_enhancement": true,
  "dimensions": [
    {
      "id": "d1",
      "text": "<verbatim fragment>",
      "dimension_type": "<type>",
      "specific_dimension": "<missing attribute>",
      "reason": "<why it is needed>"
    }
  ]
}
\end{lstlisting}
\end{minipage}
\par\addvspace{4pt}
\nointerlineskip\hrule height .45pt\relax
\end{minipage}\par
\addvspace{12pt}
\noindent\begin{minipage}[t]{.477\linewidth}\hrule height 0pt width 0pt\relax

\section{Treatment-fidelity Check}\label{app:treatment-fidelity}
\captionof{table}{Optimizer use by condition. Values are participant-level $M$ ($SD$).}
\label{tab:optimizer-results}
\Description{Comparison of optimizer use in the two AI-supported conditions. Mean participant-level usage rates are 74.1 percent in AI-completed and 73.0 percent in AI-scaffolded; mean invocation counts are 8.68 and 8.64 respectively. Mann-Whitney U tests find no significant condition difference for usage rate, with p equal to .878, or invocation count, with p equal to .887.}
{\footnotesize
\setlength{\tabcolsep}{1pt}
\renewcommand{\arraystretch}{1.14}
\begin{tabular*}{\linewidth}{@{\extracolsep{\fill}}lcc@{}}
\toprule
& \textbf{Usage rate} & \textbf{Invocations} \\
\midrule
AI-completed & 74.1\% (23.0\%) & 8.68 (3.33) \\
AI-scaffolded & 73.0\% (22.8\%) & 8.64 (3.22) \\
\midrule
Mann--Whitney $U$ & 249.00 & 248.50 \\
$p$ & .878 & .887 \\
\bottomrule
\end{tabular*}\par
\par\addvspace{4pt}
\raggedright
\textit{Note.} Mann--Whitney $U$ tests were selected because normality was not met for one condition in each outcome. No result was statistically significant.\par}

\section{Surveys}\label{app:surveys}
\subsection{Perceived Articulation Effectiveness}
\begin{itemize}\small\raggedright
    \setlength{\itemsep}{1pt}\setlength{\parsep}{0pt}
    \item I could express my intention clearly to the GenAI using the tool.
    \item The GenAI can understand my intention well.
    \item Using this tool, I feel my communication with GenAI is effective.
    \item GenAI fails to understand my intention (R).
\end{itemize}

\subsection{NASA-TLX}
\begin{itemize}\small\raggedright
    \setlength{\itemsep}{1pt}\setlength{\parsep}{0pt}
    \item Mental Demand: How much mental and perceptual activity was required? Was the task easy or demanding, simple or complex, exacting or forgiving?

    \item Effort: How hard did you have to work mentally to accomplish your level of performance?
    \item Frustration Level: How insecure, discouraged, irritated, stressed, and annoyed were you?
\end{itemize}

\subsection{Control}
\begin{itemize}\small\raggedright
    \setlength{\itemsep}{1pt}\setlength{\parsep}{0pt}
    \item It felt like I was in control of the design during the task.
    \item I feel that the AI system is like an agent, simply explaining my thoughts.
    \item I felt like the AI system was acting as a tool which I could control.
\end{itemize}

\subsection{Ownership}
\begin{itemize}\small\raggedright
    \setlength{\itemsep}{1pt}\setlength{\parsep}{0pt}
    \item I feel like I am the author of the design outcome.
    \item I am the main contributor to the design.
    \item I have made substantial contributions to the content of the result.
\end{itemize}
\end{minipage}\hfill
\begin{minipage}[t]{.477\linewidth}\hrule height 0pt width 0pt\relax

\section[Task Instructions]{Task Instructions}
\label{app:task-instruction}
\captionof{table}{Main Task Instructions.}
\label{tab:main-task-instructions}
\Description{The instructions describe the participant task, Design your Ideal Cabin. Participants choose five of eight creative angles before generating images. The angles are front exterior, backyard, bedroom, study room, living room, dining room, kitchen, and balcony. Each angle comes with optional design questions. Participants can adjust or regenerate images and then select one image for each of the five chosen angles. The task has a 50-minute time limit.}
\setlength{\fboxrule}{.45pt}
\setlength{\fboxsep}{4pt}
\noindent\fbox{%
\begin{minipage}{\dimexpr\linewidth-2\fboxsep-2\fboxrule\relax}
\small\raggedright\setlength{\parskip}{1.5pt}
\textbf{Task Instruction}

Your task is to create images for the given task (see below)
using the provided tools.

\textbf{Task description:}

Topic: \textbf{Ideal Cabin}

Use the provided tools to create images that bring your ideal cabin to life.

\textbf{Exterior:}
\begin{itemize}
    \setlength{\itemsep}{1pt}\setlength{\parsep}{0pt}
    \item \textbf{Front exterior} --- What will the cabin look like from the
    outside? What is the surrounding environment? Are there any other
    facilities nearby, like paths, gardens, or decks?
    \item \textbf{Backyard} --- What does the back of the cabin look like?
    Is there a patio, fire pit, hammock area, or garden space?
\end{itemize}

\textbf{Interior:}
\begin{itemize}
    \setlength{\itemsep}{1pt}\setlength{\parsep}{0pt}
    \item \textbf{Bedroom} --- What's the layout, lighting, and mood you want?
    \item \textbf{Study room} --- What kind of workspace, storage, and
    atmosphere fits how you'd use it?
    \item \textbf{Living room} --- What's the seating, focal point, and
    overall vibe?
    \item \textbf{Dining room} --- What's the table setting, lighting,
    and connection to other spaces?
    \item \textbf{Kitchen} --- What's the countertop and cabinet style?
    Is there an island or breakfast bar?
    \item \textbf{Balcony} --- What view do you see, and how is the space
    furnished?
\end{itemize}

That's \textbf{8 angles in total} (2 exterior + 6 interior).

\textbf{Choose 5 of the 8 angles.}
You can create and work in only 5 conversational sessions, so select
the 5 angles that interest you most before generating images.

For each chosen room/angle, feel free to also think about materials,
colors, and any personal touches that make it feel like \emph{your}
ideal cabin.

You're welcome to explore different styles or layouts, and if a generated
image isn't quite what you imagined, feel free to
\textbf{keep adjusting or regenerating} until you're happy with it.

After generation, select \textbf{5 images} (covering 5 of the 8 angles
above) to fully capture your ideal cabin.

\textbf{Time Limit:} You'll have up to \textbf{50 minutes} to finish this task.
\end{minipage}%
}\par
\end{minipage}\par
\newpage

\noindent\begin{minipage}[t]{.477\linewidth}\hrule height 0pt width 0pt\relax

\section[Coding for Rendering Media]{Coding for Rendering Media}
\label{app:rendering-media}
\small\raggedright\setlength{\parskip}{2pt}
To account for broad differences in realized visual appearance, we coded the final selected images as either \textit{photorealistic} or \textit{illustrative}, allowing us to capture the primary visual distinction in the dataset while avoiding the severe class imbalance associated with more fine-grained rendering-medium categories.
Two researchers independently coded a 25\% subset of the images, yielding a nominal Krippendorff's $\alpha$ of 0.814. After resolving all disagreements through discussion, they finalized the coding scheme, which one researcher then applied to the remaining images.
The final coding results are described in Table~\ref{tab:rendering-medium-by-condition}.
\par\addvspace{6pt}
\captionof{table}{Distribution of rendering-medium codes across conditions. Values are numbers of selected images, with within-condition percentages shown in parentheses.}
\label{tab:rendering-medium-by-condition}
\Description{A four-column table compares photorealistic and illustrative images across the three conditions. Each condition contributed 110 selected images. Baseline had 69 photorealistic and 41 illustrative images, AI-completed had 70 and 40, and AI-scaffolded had 74 and 36. Across all 330 images, 213 were photorealistic (64.5 percent) and 117 were illustrative (35.5 percent).}
{\footnotesize
\setlength{\tabcolsep}{1pt}
\renewcommand{\arraystretch}{1.16}
\begin{tabular*}{\linewidth}{@{\extracolsep{\fill}}lrrr@{}}
  \toprule
  Condition & Photorealistic & Illustrative & Total \\
  & $n$ (\%) & $n$ (\%) & $N$ \\
\midrule
    Baseline & $69$ ($62.7\%$) & $41$ ($37.3\%$) & $110$ \\
    AI-completed & $70$ ($63.6\%$) & $40$ ($36.4\%$) & $110$ \\
    AI-scaffolded & $74$ ($67.3\%$) & $36$ ($32.7\%$) & $110$ \\
    \midrule
    Total & $213$ ($64.5\%$) & $117$ ($35.5\%$) & $330$ \\
    \bottomrule

  \end{tabular*}\par}
\end{minipage}\hfill
\begin{minipage}[t]{.477\linewidth}\hrule height 0pt width 0pt\relax

\section{Primary Action Selection Procedure}
\label{app:primary-action-selection}

\small\raggedright\setlength{\parskip}{2pt}
Each prompt turn could receive multiple action codes because a single
prompt may express several intentions. We therefore derived a single
final primary action to represent the
dominant action of each turn.
The primary action was selected according to the following ordered rules.

\begin{enumerate}
    \setlength{\itemsep}{1pt}\setlength{\parsep}{0pt}

    \item \textbf{New-scene rule.}
    If \texttt{INIT} was the only structural action among
    \texttt{INIT}, \texttt{RECONCEIVE}, and \texttt{REPLACE},
    \texttt{INIT} was selected. The prompt could also include nonstructural codes. This rule captures prompts whose dominant purpose was to
    establish a new scene or image goal while also specifying objects,
    composition, or visual attributes.

    \item \textbf{Whole-scene redirection rule.}
    If \texttt{RECONCEIVE} was the only structural action,
    \texttt{RECONCEIVE} was selected. This rule captures prompts that
    redirected the overall scene, function, or design concept.

    \item \textbf{Explicit-substitution rule.}
    If \texttt{REPLACE} was the only structural action,
    \texttt{REPLACE} was selected. This rule captures prompts that
    explicitly substituted one element for another, even when the
    prompt also involved changes to attributes or composition.

    \item \textbf{Main-action rule.}
    Identify the main independent request in the original prompt.
    Its action is primary. Actions expressed as supporting details,
    means, purposes, exceptions, or constraints are secondary.

\end{enumerate}
\end{minipage}\par
\section{Statistical Summary}\label{app:statistical-summary}
\noindent\begin{minipage}{\linewidth}
\captionof{table}{Quantitative outcomes by condition. Participant-level values are $M$ ($SD$). $\dagger\, .05 \leq p < .06$, $^{*}p<.05$, $^{**}p<.01$.}
\label{tab:quantitative-results}
\Description{A statistical summary compares ten outcomes across Baseline, AI-completed, and AI-scaffolded. AI-completed has significantly lower workload and ownership than Baseline, and both optimizer conditions have significantly fewer sessions reaching seven or more turns. Articulation effectiveness, sense of control, average turns, words edited per turn, and prompt-writing time per turn show no significant condition differences. Creative originality differs in the overall test (p equals .049), with the AI-scaffolded versus Baseline comparison at adjusted p equals .053. AI-scaffolded has significantly higher creative diversity than Baseline (adjusted p equals .028). The table gives condition means, standard deviations where applicable, test statistics, effect sizes, and pairwise results.}
\footnotesize
  \setlength{\tabcolsep}{2.3pt}
  \renewcommand{\arraystretch}{1.12}
  \resizebox{\linewidth}{!}{%
  \begin{tabular}{@{}lccclcll@{}}
    \toprule
    \textbf{Measure} & \textbf{Baseline} & \textbf{AI-completed} & \textbf{AI-scaffolded} & \multicolumn{4}{c}{\textbf{Statistical Test}} \\
    \cmidrule(lr){5-8}
     & $M$ ($SD$) & $M$ ($SD$) & $M$ ($SD$) & \textbf{Test} & \textbf{Statistic} & \textbf{$p$} & \textbf{Effect size / post hoc} \\
    \midrule
    \multicolumn{8}{@{}l}{\textbf{\textit{RQ1: Co-creation perceptions}}} \\
    Workload & 3.52 (0.98) & 2.74 (1.06) & 3.03 (0.87) & one-way ANOVA & $F(2,63)=3.54$ & $.035^{*}$ & $\eta^2=.10$; B$>$C$^{*}$ \\
    Articulation effectiveness & 5.72 (0.79) & 5.74 (0.74) & 5.65 (0.90) & Kruskal--Wallis & $H(2)=0.01$ & $.997$ & $\epsilon^2=.00$; -- \\
    Sense of control & 5.83 (0.97) & 5.50 (1.37) & 5.76 (0.81) & Kruskal--Wallis & $H(2)=0.30$ & $.862$ & $\epsilon^2=.00$; -- \\
    Ownership & 5.71 (0.96) & 4.91 (1.00) & 5.52 (1.01) & Kruskal--Wallis & $H(2)=8.43$ & $.015^{*}$ & $\epsilon^2=.10$; B$>$C$^{*}$ \\
    \midrule
    \multicolumn{8}{@{}l}{\textit{\textbf{RQ2: Interaction behaviors}}} \\
    Average number of turns per session & 3.28 (1.52) & 2.45 (0.80) & 2.56 (1.08) & Welch ANOVA & $F(2,39.60)=2.55$ & $.091$ & $\eta^2=.09$; -- \\
    Sessions with $\geq 7$ turns & 0.59 (0.91) & 0.00 (0.00) & 0.09 (0.29) & Kruskal--Wallis & $H(2)=12.50$ & $.002^{**}$ & $\epsilon^2=.17$; B$>$C$^{**}$, B$>$S$^{*}$ \\
    Average words edited per turn & 28.50 (17.28) & 32.13 (15.38) & 31.06 (16.71) & Kruskal--Wallis & $H(2)=1.01$ & $.605$ & $\epsilon^2=.00$; -- \\
    Average prompt-writing time per turn (s) & 59.78 (35.16) & 62.04 (24.36) & 81.44 (37.95) & Kruskal--Wallis & $H(2)=5.17$ & $.076$ & $\epsilon^2=.05$; -- \\
    \midrule
    \multicolumn{8}{@{}l}{\textit{\textbf{RQ3: Creative space of co-creation outcomes}}} \\
    Creative originality & 0.161 (0.036) & 0.167 (0.042) & 0.197 (0.037) & Permutation KW & $H(2)=10.29$ & $.049^{*}$ & $\epsilon^2=.13$; B$<$S$^{\dagger}$ \\
    \multirow{3}{*}{Creative diversity$^{a}$}
    & \multirow{3}{*}{0.205}
    & \multirow{3}{*}{0.222}
    & \multirow{3}{*}{0.261}
    & \multirow{3}{*}{Label permutation}
    & $\Delta M_{\mathrm{B-C}}=-.017$
    & $1.000$
    & 10,000 permutations \\
    & & & & & $\Delta M_{\mathrm{B-S}}=-.056$
    & $.028^{*}$
    & B$<$S$^{*}$ \\
    & & & & & $\Delta M_{\mathrm{C-S}}=-.039$
    & $.235$
    & \\
    \bottomrule
  \end{tabular}}
  \par\addvspace{4pt}
  {\raggedright
    \footnotesize\textit{Note.} B=Baseline; C=AI-completed; S=AI-scaffolded. $^{a}$Diversity is the equal-session mean across eight creative-angle sessions per condition, so an SD is not applicable.
  \par}
\end{minipage}\par
\addvspace{10pt}
\noindent\begin{minipage}{\linewidth}
\captionof{table}{Behavioral editing measures and their associations with ownership.}
\label{tab:behavioral-editing-measures}
\Description{A table summarizes two exploratory editing measures and their correlations with ownership. Participants edited an average of 5.97 words beyond their original input per turn in AI-completed and 4.92 in AI-scaffolded (p equals .787). In AI-scaffolded, participants provided free-text answers in an average of 19.97 percent of optimizer invocations. The ownership correlations are minus .247 for words edited after controlling for condition (p equals .111) and minus .090 for custom-input rate within AI-scaffolded (p equals .690).}
\small
\setlength{\tabcolsep}{4pt}

\begin{tabular*}{\linewidth}{@{\extracolsep{\fill}}p{.25\linewidth}ccccc@{}}
\toprule
\textbf{Behavioral measure}
& \textbf{AI-completed}
& \textbf{AI-scaffolded}
& \textbf{\shortstack{Between-condition\\$p$}}
& \textbf{\shortstack{Correlation with\\ownership ($\rho$)}}
& \textbf{$p$} \\
\midrule

\raggedright Average words edited beyond original input per turn
& 5.97 (7.52)
& 4.92 (6.13)
& .787
& $-.247$
& .111 \\

Custom-input rate (\%)
& N/A
& 19.97 (20.36)
& N/A
& $-.090$
& .690 \\

\bottomrule
\end{tabular*}

\par\addvspace{4pt}
\parbox{\linewidth}{\footnotesize
\textit{Note.} The between-condition $p$ value was obtained using a
two-sided Mann--Whitney $U$ test. For average words edited beyond
original input, $\rho$ is a partial Spearman correlation controlling
for condition. For custom-input rate, $\rho$ is a Spearman correlation calculated
within the AI-scaffolded condition.
}
\end{minipage}\par
}
\end{document}

%% file: SECTIONS/1-Introduction.tex
\section{Introduction}

Generative AI (GenAI) is increasingly used as a collaborative partner in human-AI co-creation. 
In co-creation, prompts function not only as commands to the model but also as a medium through which users translate emerging intentions, constraints, preferences, and exploratory directions into forms that the model can act upon \cite{DesignPrinciple2024weisz, MetacognitiveDemand2024tankelevitch, ChoiceoverControl2023dang}. 
This translation can often be challenging. Users’ initial prompts are frequently vague, underspecified, or lack contextual detail \cite{Johnny2023zamfirescu, BridgingGulf2024subramonyam}.
As a result, they may engage in repeated trial-and-error interactions \cite{Johnny2023zamfirescu, Promptomatix2025murthy}, or prematurely accept AI-generated ideas that appear plausible but do not fully reflect their underlying goals \cite{AIorMe2024mahdavi, PartneringGenerativeAI2026maier}.
These difficulties are particularly evident when co-creating images with the text-to-image (T2I) AI models. The issue of verbalization across different modalities \cite{DesignGuidelines2022, AIorMe2024mahdavi}, along with the greater domain knowledge required \cite{DesignGuidelines2022, TaxonomyT2I2024Oppenlaender}, highlights the complexity of the process.
At the same time, in prompt-centric T2I workflows, particularly those with limited support for direct image manipulation, prompts serve as a primary means through which users articulate creative intentions and steer image generation  \cite{ReviewGenAIImageTool2026park,AIorMe2024mahdavi}.

Prior work has developed a range of tools to help users formulate more explicit and actionable instructions. Some automatically complete or rewrite users' prompts \cite{Reprompt2023wang, Promptcharm2024wang, PromptingDiscovery2024almeda, Expandora2025choi}. Others identify missing information, suggest directions, or provide structured dimensions that help users articulate their intentions \cite{PromptCrafter2023baek, Promptify2023brade, DesignWeaver2025tao, Creativeconnect2024choi}. 
By refining underspecified prompts into more explicit, structured, and actionable instructions 
\cite{BridgingGulf2024subramonyam, MetacognitiveDemand2024tankelevitch, TeamEmbrace2024han}, these tools can help reduce users’ articulation burden and assist in translating creative intentions into concrete word descriptions for GenAI to understand.

Yet, in human-AI co-creation, the central issue is not only how AI tools improve artifact quality, but also how humans and AI negotiate their work and effort, and how such negotiation and communication influence the co-creation process and outcomes \cite{COFI2023rezwana, SecondMind2024wan, ExploringCollaborationPatterns2025zhang}. 
Prior work has explored that AI assistance can offload creative work and reduce perceived workload \cite{AIGC-SupportedDesignIdeation2025fu, AICMusicOwnership2026}, but earlier or more autonomous involvement may reduce creators' control and psychological ownership of the resulting artifacts \cite{TimingMatters2025qin, HowPromptingEditingOwnership2026pennanen, AICMusicOwnership2026}.
AI-generated suggestions can also induce fixation and limit the number, variety, or originality of explored ideas \cite{GenAIFixation2024wadinambiarachchi, ExplorationvsFixation2025wen}.
Recent research has therefore investigated how the positioning and initiative of AI shape users' participation in creative work \cite{ProductiveVsReflective2025xu, ControlIsTrajectory2026issak, ExploringCollaborationPatterns2025zhang, PartneringGenerativeAI2026maier}, trying to mitigate fixation, homogenization, and loss of agency.

AI prompt refinement tools intervene in the instructions that assist users' articulation rather than generating the final creations themselves. 
On the one hand, AI prompt refinement may strengthen users’ ownership by helping them communicate creative intentions that would otherwise be difficult to express \cite{LongerPrompts2025joshi, IntentFlow2025kim}. On the other hand, when AI supplies creative details on users’ behalf, users may attribute more of the resulting artifact to AI rather than themselves \cite{AIGhostwriter2024draxler, HowPromptingEditingOwnership2026pennanen}.
Different forms of prompt refinement may also influence how users develop emerging intentions, seek assistance, and explore creative alternatives throughout iterative co-creation. 
However, existing prompt refinement approaches have largely been studied within distinct systems, leaving it unclear how different ways of involving AI in intention articulation shape the co-creation process under comparable conditions.
Understanding these differences can inform how prompt refinement support can be tailored to specific tasks and goals to facilitate effective elaboration and sustain users’ creative participation.

To address these gaps, we compare two forms of prompt refinement support (\textit{the AI-completed optimizer} and \textit{the AI-scaffolded optimizer}) with a baseline condition.
We conducted a between-subjects experiment with 66 participants using a conceptual image design task \cite{ConceptualDesign}, complemented by follow-up interviews. 
In the \textit{Baseline condition}, participants completed the task using a T2I model without any prompt refinement. 
In the \textit{AI-completed condition}, participants completed the task with a T2I model and a prompt optimizer that automatically supplemented or rewrote an existing user prompt into a more complete, specific, and structured prompt that could be used directly. 
In the \textit{AI-scaffolded condition}, participants completed the task with a T2I model and a prompt optimizer that pointed out missing information, suggested directions for improvement, and allowed users to fill in the missing content in prompts themselves.

We ask the following research questions:
\begin{itemize}
    \item \textbf{RQ1:} How do the two prompt optimizers (AI-completed optimizer \& AI-scaffolded optimizer) affect users’ perceptions of co-creation, including their perceived intention articulation, workload, control, and ownership?
    \item \textbf{RQ2:} How do the two prompt optimizers shape users' interaction behaviors and prompting strategies in co-creation?
    \item \textbf{RQ3:} How do the two prompt optimizers affect exploration of the co-creative space?
\end{itemize}

The results reveal different interaction perceptions and patterns between the two prompt optimizers. 
Participants using the AI-completed optimizer reported lower workload but also reduced ownership, with the optimizer adding details they did not specify.
Participants using the AI-scaffolded optimizer created more visually diverse designs and reported encouragement to explore different alternatives.
Moreover, we found that participants’ perceived effectiveness in communicating their creative intentions emerged as an independent factor that was positively associated with ownership.
Together, these findings suggest that integrating prompt refinement support shapes how users engage in co-creation with GenAI and relate to co-created outcomes.

Overall, this work makes the following contributions to the HCI field:
\begin{itemize}
    \item We provide empirical evidence on how different forms of prompt refinement shape the human-GenAI co-creation process. Holding the task, base T2I model, and core image-generation workflow constant, we compared the effects of different prompt-refinement supports on users' perceptions, prompting practices, and creative exploration.
    \item We derive design implications for human-centered prompt-refinement tools, proposing design directions for supporting co-articulation through reflective scaffolding, sustaining users’ agency in elaborating creative intentions and providing dynamic prompt-refinement support.
\end{itemize}

%% file: SECTIONS/2-Related-Work.tex
\section{Related Work}

\subsection{Intention Articulation in Human-AI Co-creation}

GenAI is increasingly integrated into creative workflows, serving as a co-creation partner \cite{COFI2023rezwana, ExploringCollaborationPatterns2025zhang, SecondMind2024wan, PartneringGenerativeAI2026maier}.
Prompts remain the most common way for users to communicate with GenAI during co-creation, but it is considered quite difficult to articulate intentions clearly to them, especially for non-AI experts \cite{Johnny2023zamfirescu, IntentTagging2025gmeiner, Interaction-AugmentedInstruction2026shen}. 
LLM behavior can be highly sensitive to how an instruction is phrased, such that semantically similar prompts may elicit substantially different responses \cite{BridgingGulf2024subramonyam, HerdingAICats2023zamfirescu}.
Non-experts therefore often explore prompts opportunistically and experience prompt-based interaction as brittle \cite{AIorMe2024mahdavi, PromptingDiscovery2024almeda}.
Meanwhile, during creation, users' intentions are always vague, emerging \cite{SecondMind2024wan, IntentFlow2025kim} and hard to describe, a situation that corresponds to the process of envisioning described by \citet{BridgingGulf2024subramonyam}. 
They further highlighted how instructing the LLM to do the task is one of the misalignments during the process, which can lead to repeated trial-and-error, additional cognitive burden, and a persistent gap between users' evolving intentions and the model's actual output \cite{MetacognitiveDemand2024tankelevitch}.

The challenge of intention articulation can be even greater in cross-modal human-AI co-creation.
In prompt-centric T2I workflows with limited support for direct manipulation, the model realizes users’ visual ideas while users steer the resulting artifact primarily through prompts. This separation between intention articulation and artifact realization makes the wording of creative intentions a consequential part of the co-creation process \cite{ReviewGenAIImageTool2026park,Ai-instruments2025riche}. As a result, prompts become their primary means of controlling the final artwork by expressing their creative intentions.
However, this reliance on text prompts requires users to translate intentions concerning non-textual artifacts into verbal descriptions, which introduces an additional challenge to intention articulation.
For example, in T2I generation, users may struggle to describe visual attributes such as the intended image's style, atmosphere, and composition \cite{DesignGuidelines2022,AIorMe2024mahdavi,BestQuery2025kim}. T2I prompts can also require specialized vocabulary and remain opaque to non-experts \cite{Promptcharm2024wang, TaxonomyT2I2024Oppenlaender}.

These challenges motivate \textit{prompt refinement support}, a kind of AI-mediated support that helps users translate vague or emerging intentions into more explicit and model-interpretable instructions.

\subsection{Prompt Refinement Support for GenAI Image Generation}\label{sec:prompt-refinement-work}

HCI and AI research has proposed a range of methods to help users construct prompts and communicate with T2I models \cite{ReviewGenAIImageTool2026park}. 
Among them, text input remains a fundamental domain for interacting directly with these models \cite{ReviewGenAIImageTool2026park}.

Some tools automatically expand or rewrite underspecified inputs into more specific, structured prompts that users can apply directly \cite{Reprompt2023wang, Promptcharm2024wang, PromptingDiscovery2024almeda, Expandora2025choi}.
For instance, RePrompt \cite{Reprompt2023wang} uses an editing rubric derived from interpretable text features to rewrite prompts for more precise emotional expression, and PromptCharm refines novices' initial prompts before supporting further multimodal refinement \cite{Promptcharm2024wang}.
DreamSheets \cite{PromptingDiscovery2024almeda} and Expandora \cite{Expandora2025choi} use LLM-driven functions in spreadsheet and pipeline workflows to expand a seed prompt into multiple variants for exploration.
Across these systems, AI takes primary responsibility for converting an initial idea into executable prompt content, allowing users to begin from a more elaborated description while leaving open how much users can inspect, edit, or reject that description.

Other tools make articulation more visible and manageable by surfacing missing information, asking questions, or suggesting keywords and design dimensions while leaving users to fill in the content themselves \cite{PromptCrafter2023baek, Promptify2023brade,  DesignWeaver2025tao, Creativeconnect2024choi}.
For instance, PromptCrafter \cite{PromptCrafter2023baek} asks LLM-generated questions to help users refine their intentions, and Promptify \cite{Promptify2023brade} offers suggestions through iterative feedback.
DesignWeaver \cite{DesignWeaver2025tao} exposes key design dimensions in a palette that users can combine into prompts, and CreativeConnect \cite{Creativeconnect2024choi} presents conceptual keywords as incomplete sketches for users to discover and recombine.
Thus, instead of directly articulating, these systems aim to make the process of articulation more visible and manageable to users.

Both approaches can help users articulate emerging intentions and explore creative directions \cite{Expandora2025choi, PromptingDiscovery2024almeda, Creativeconnect2024choi, DesignWeaver2025tao}.
However, they engage participants in articulating creative intentions in different ways.
In the literature reviewed here, these forms of prompt refinement are typically introduced as components of distinct systems rather than examined as directly comparable alternatives. Consequently, any observed differences may also reflect variation in task type, interface design, model capability, or evaluation measures, 
making it difficult to isolate how different forms of prompt refinement support shape co-creation.
Addressing this gap is important because different ways of involving AI may shape users’ participation in the co-creation process \cite{VariedScaffolding2024dhillon, AIGhostwriter2024draxler, TimingMatters2025qin, PartneringGenerativeAI2026maier, ProductiveVsReflective2025xu}.

Therefore, we conceptualize and implement two forms of prompt refinement support, which we refer to as an \textit{AI-completed optimizer} and an \textit{AI-scaffolded optimizer}.
By holding the base T2I model, task, and interface elements comparable across the conditions, our study examines how the two prompt optimizers influence image co-creation.

\subsection{AI Involvement in Human-AI Co-creation}

Prior HCI research has shown that the effects of AI assistance on creative processes depend not only on whether AI is involved, but also on \textit{how} it is involved \cite{COFI2023rezwana, SecondMind2024wan, ExploringCollaborationPatterns2025zhang}. 
Differences in timing \cite{TimingMatters2025qin}, positioning \cite{ProductiveVsReflective2025xu}, and the degree of automation and initiative \cite{ExploringCollaborationPatterns2025zhang} can redistribute cognitive and creative work between users and AI.

One important consequence of such differences in AI involvement is users' \textit{ownership} of co-created outcomes. 
Prior research connects ownership to how and how much users participate in producing the outcome. 
For example, greater user influence over AI-assisted generation has been associated with stronger perceived ownership, and greater AI contribution can weaken that sense of ownership \cite{AIGhostwriter2024draxler}. More automation or intervention may improve task support and performance while introducing trade-offs in ownership \cite{VariedScaffolding2024dhillon}. 
Recent work treats creative ownership as a distinct aspect of human-AI co-creation, rather than assuming that users experience an AI-assisted outcome as their own simply because they can interact with, revise, or select it \cite{ParadigmCreativeOwnership2026polimetla}. Studies of AI-assisted writing also suggest that when and how much AI contributes can affect perceived ownership and the resulting work \cite{FromPlanningToRevision2026gero, HowPromptingEditingOwnership2026pennanen}.

Different forms of AI involvement can also shape the \textit{creative space} that users explore. 
Early exposure to AI-generated ideas may steer subsequent work and sometimes constrain independently developed directions \cite{TimingMatters2025qin}. Other work further distinguishes between AI support that primarily generates content for users and AI support that encourages users to reflect on, elaborate, and develop their own ideas \cite{ProductiveVsReflective2025xu, MetacognitiveSupportAgents2025gmeiner}. 
In creative ideation, \citet{PartneringGenerativeAI2026maier} reported that different arrangements of human and AI contributions can affect both ownership and idea diversity, illustrating the distinction between model-led completion and human-led reflection.

Prompt construction is a comparatively underexamined stage of AI involvement.
In human-AI co-creation, prompts do not merely transmit already fully formed intentions to a model. Constructing and revising prompts can also involve progressively specifying, steering, and elaborating creative intentions that are not yet fully articulated \cite{Johnny2023zamfirescu, BridgingGulf2024subramonyam}. 
Who takes the initiative in prompt construction can shape prompting behaviors and task outcomes \cite{PromptPilot2025kim}, and users' involvement in prompting can shape how they experience the resulting artifact \cite{HowPromptingEditingOwnership2026pennanen}.
Prompt construction, therefore, is not merely an interface-level mechanism for improving communication with AI; it can also constitute a consequential stage in which human and AI contributions jointly shape emerging creative intentions and users' relationships with the eventual outcomes.

In cross-modal co-creation with T2I models, users express intended visual qualities such as style, atmosphere, and composition in text prompts \cite{DesignGuidelines2022, AIorMe2024mahdavi, DesignWeaver2025tao}. As their ideas take shape, writing and revising prompts can help users clarify what they want to create and guide how the model realizes their intentions in an image. In T2I workflows with limited direct image editing, AI prompt refinement support can help users articulate desired changes and guide subsequent image generation through prompt revisions \cite{Adaptivesliders2025jain}. 
It remains unclear how users' perceived ability to express their intentions, cognitive experiences, interaction behaviors, and sense of ownership over their designs vary across forms of AI prompt refinement support, or how the creative space reflected in the resulting designs varies across these forms of support.

%% file: SECTIONS/3-Method.tex
\section{Method}

Drawing on prior work (Section~\ref{sec:prompt-refinement-work}), we developed two prompt refinement optimizers.
To explore how prompt refinement support shapes human-GenAI image co-creation, we conducted a between-subjects experiment and follow-up interviews. We randomly assigned 66 eligible participants to the Baseline, AI-completed, and AI-scaffolded conditions (\(n=22\) each).

\subsection{Condition Design}

\begin{itemize}
    \item \textbf{No Prompt Optimizer (Baseline) Condition}.
This condition serves as a control group. Participants co-created images with the T2I model using only their original prompts, reflecting typical use without prompt refinement support.
    \item \textbf{AI-completed Condition}. Participants could refine prompts with the AI-completed optimizer (Figure~\ref{fig:AI-completed-optimizer}).
After participants entered a prompt and clicked “Optimize Prompt” (Figure~\ref{fig:interface}), the optimizer automatically added specifics and structure by supplementing or rewriting it (Figure~\ref{fig:AI-completed-optimizer}(a)). Participants could use the revised prompt as is or keep editing it with further suggestions (Figure~\ref{fig:AI-completed-optimizer}(b)).
    \item \textbf{AI-scaffolded Condition}. The AI-scaffolded optimizer dynamically generated clarifying questions and options for underspecified dimensions in the current prompt (Figure~\ref{fig:AI-scaffolded-optimizer}).
Participants built the optimized prompt by selecting or entering answers (Figure~\ref{fig:AI-scaffolded-optimizer}(a)) and could revise it through further clarifying questions (Figure~\ref{fig:AI-scaffolded-optimizer}(b)).
Following HCI work on scaffolding for creative exploration and reflection \cite{DesignWeaver2025tao, ProductiveVsReflective2025xu}, we use the term "AI-scaffolded" because this optimizer guides participants in articulating their intentions while allowing them to specify their preferences. \footnote{We use “scaffolding” in this context without implying the gradual withdrawal of support as users’ abilities improve.}

\end{itemize}

\definecolor{promptblue}{RGB}{149, 212, 236}
\newcommand{\colorswatch}[1]{%
    \textcolor{#1}{\rule{0.9em}{0.9em}}%
}

\begin{figure}
    \centering
    \includegraphics[width=0.85\linewidth]{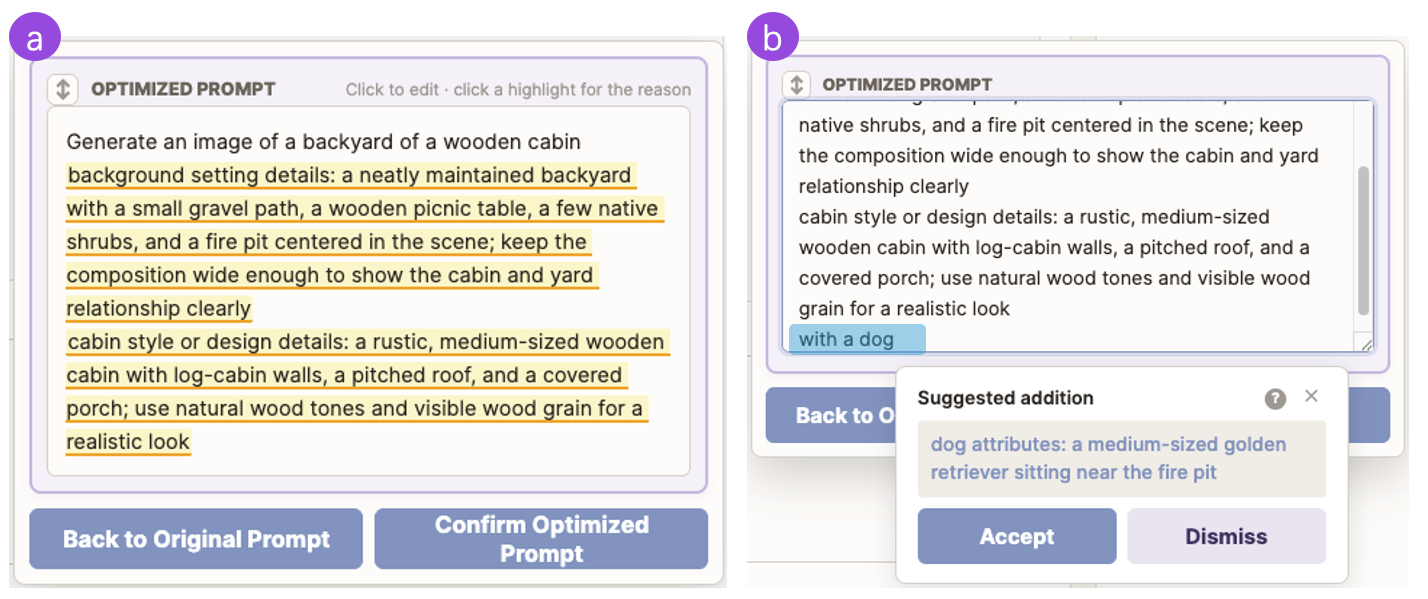}
    \caption{\textbf{AI-completed Optimizer}: (a) The optimizer automatically supplements or rewrites the original prompt into a more complete, specific, and structured prompt with highlights demonstrating the changes. (b) When further modifications are made to the prompt (highlighted in \colorswatch{promptblue} blue in the image), the AI-completed optimizer also provides suggestions directly based on the changes.}
    \Description{Two screenshots show the AI-completed optimizer during initial refinement and live editing. In panel (a), the system expands a short request for a backyard with a wooden cabin by adding highlighted specifications for the setting, cabin style, materials, and composition; the user can return to the original prompt or confirm the optimized version. In panel (b), after the user adds 'with a dog,' a pop-up suggests a more specific dog description and provides Accept and Dismiss controls.}
    \label{fig:AI-completed-optimizer}
\end{figure}

\begin{figure}
    \centering
    \includegraphics[width=0.85\linewidth]{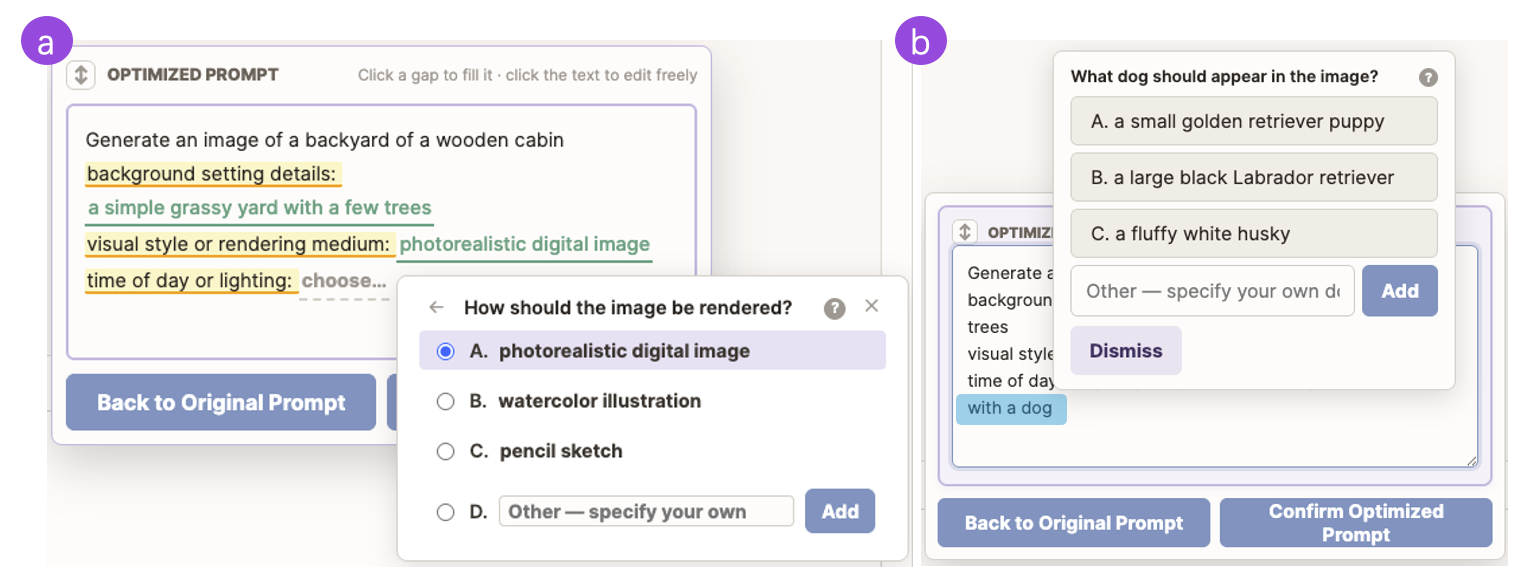}
    \caption{\textbf{AI-scaffolded Optimizer}: (a) The optimizer generates clarifying questions and three specific preset options for unclear parts in the original prompt, while also allowing participants to make custom inputs. (b) When further modifications are made to the prompt (highlighted in \colorswatch{promptblue} blue in the image), the AI-scaffolded optimizer still asks clarifying questions to provide further suggestions based on the changes.}
    \Description{Two screenshots show the AI-scaffolded optimizer eliciting details through questions. In panel (a), gaps in a prompt about a backyard and wooden cabin identify unspecified background, rendering style, and lighting; a pop-up asks how the image should be rendered and offers three preset choices, a custom-entry field, and an Add button. In panel (b), after the user adds 'with a dog,' the optimizer asks what kind of dog should appear and offers three dog choices plus a custom option, leaving the user to select or supply the detail.}
    \label{fig:AI-scaffolded-optimizer}
\end{figure}

\subsection{Experiment Platform}

We built the web platform with Vue.js and Django for the front and back ends, respectively, and hosted it on AWS EC2 for stable access. We used OpenAI's GPT Image 2\footnote{\url{https://developers.openai.com/api/docs/models/gpt-image-2}} to generate images and adapted GPT-5.4 mini\footnote{\url{https://developers.openai.com/api/docs/models/gpt-5.4-mini}} for prompt refinement.

\subsubsection{User Interface}

\begin{figure}
    \centering
    \includegraphics[width=0.8\linewidth]{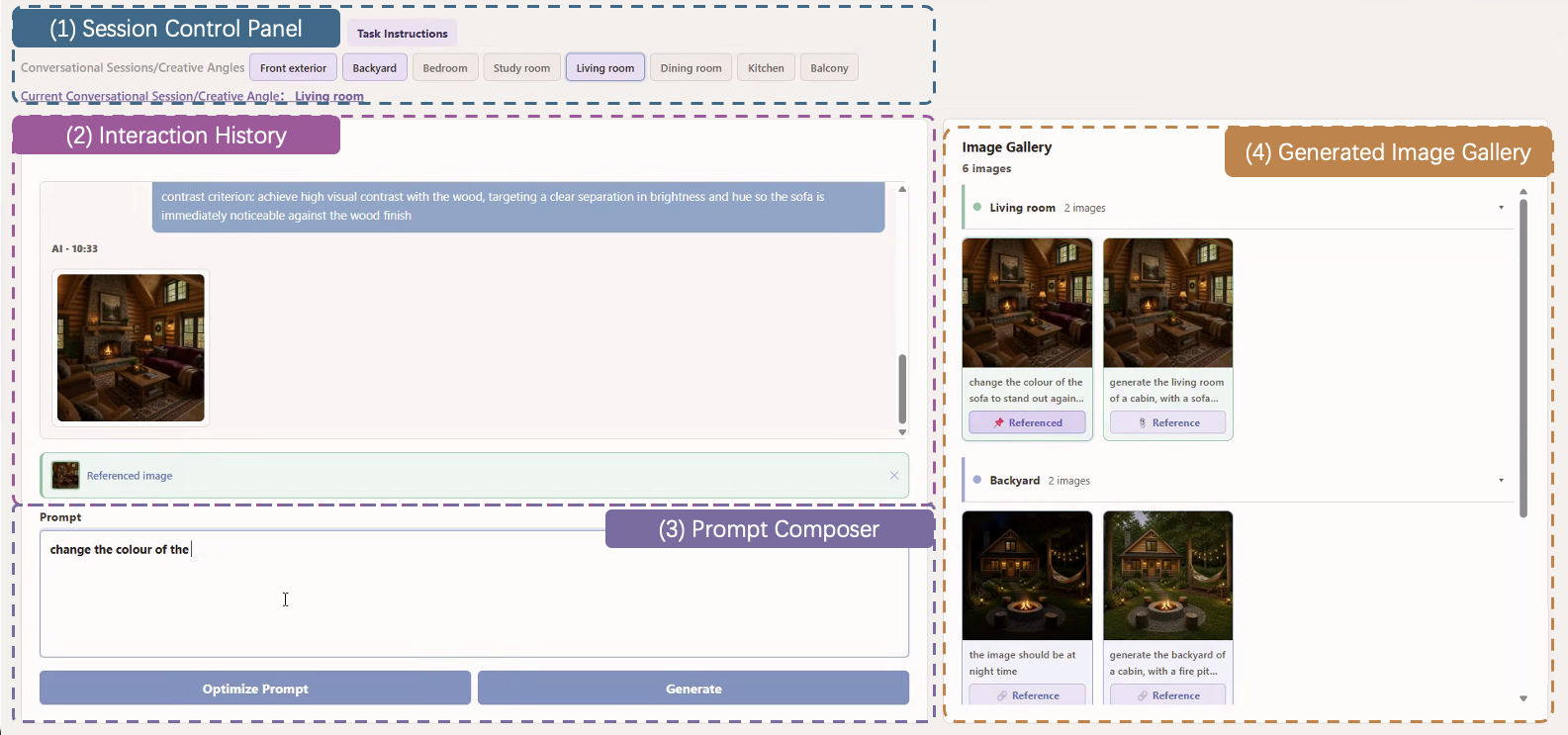}
    \caption{The system used in the study, consisting of four main components: (1) the \textbf{Session Control Panel} for switching between creative-angle sessions; (2) the \textbf{Interaction History} for reviewing prior interactions within each session; (3) the \textbf{Prompt Composer} for entering, optimizing, and submitting prompts for image generation; and (4) the \textbf{Generated Image Gallery} for reviewing generated images and reusing images as references for subsequent generations.}
    \Description{Screenshot of the experimental image-generation platform divided into four labeled regions. A session-control panel runs across the top and provides tabs for eight creative-angle sessions. The left side contains an interaction history with prior prompts, generated images, and a reference-image field; a prompt composer with Optimize Prompt and Generate buttons appears below it. A generated-image gallery on the right groups image thumbnails by session and allows an image to be selected as a reference.}
    \label{fig:interface}
\end{figure}

Figure \ref{fig:interface} shows the interface of the platform, consisting of four main components:

\textit{\textbf{(1) Session Control Panel:}} Participants can click the buttons to switch between sessions to interact with the T2I model and create images from different creative angles.

\textit{\textbf{(2) Interaction History:}} Participants can review their interaction history with the T2I model in each session.

\textit{\textbf{(3) Prompt Composer:}} Participants input their original prompts first. Then, they can choose to click the ``Optimize Prompt'' button to get an optimized prompt, or they can click the ``Generate'' button to generate images directly.

\textit{\textbf{(4) Generated Image Gallery:}} Participants could view all generated images across sessions and use any of them as a reference in the current generation round.

\subsubsection{Prompt Refinement Process}\label{sec:prompt-refinement-process}
\begin{figure*}
    \centering
    \includegraphics[width=0.95\linewidth]{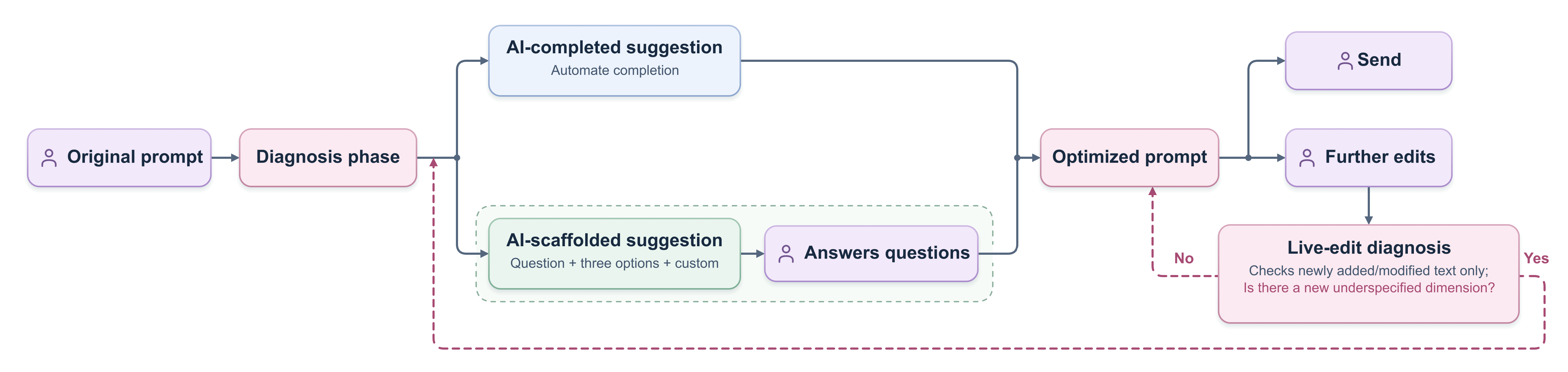}
    \caption{\textbf{Prompt Refinement Workflow}: The figure shows how the two optimizers proceed when the initial prompt needs refinement. Both optimizers share the same \textit{diagnosis phase} but differ in how they address underspecified dimensions: the AI-completed optimizer directly provides suggestions, whereas the AI-scaffolded optimizer asks clarifying questions with preset options and allows custom inputs. During \textit{live editing}, newly added or modified text is examined to trigger further refinement if new underspecified dimensions are identified (dashed arrows).}
    \Description{A flowchart shows how the two optimizers refine a prompt and respond to later edits. After a shared diagnosis step, the AI-completed branch fills in missing details automatically. The AI-scaffolded branch asks questions with three preset options and a custom response, then uses the user's answers. Both branches produce an optimized prompt that the user can send or edit. Further edits trigger a check of the new or modified text. If the check finds a new underspecified detail, the flow returns to the corresponding suggestion branch. Otherwise, it returns to the edited prompt.}
    \label{fig:workflow}
\end{figure*}

The workflow of the prompt refinement in Figure \ref{fig:workflow} contains three phases: the \textbf{\textit{diagnosis phase}}, the \textbf{\textit{suggestion phase}}, and the \textbf{\textit{live-editing phase}}. The AI-completed optimizer and the AI-scaffolded optimizer share the same diagnosis phase but differ in the suggestion and live-editing phases. Both use instruction prompts adapted from a public GitHub repository \cite{Prompt_optimizerGithub}, with the full prompts in Appendix~\ref{app:prompt-optimizer-templates}.

\textbf{\textit{(1) Diagnosis phase.}}
The optimizer reviews the user’s prompt and decides whether it needs to be refined at this stage. If refinement is required, the optimizer identifies the vague expression and returns the missing dimensions it deems necessary to optimize (up to a maximum of four, to prevent user overload).

\textbf{\textit{(2) Suggestion phase.}}
For the AI-completed optimizer, it receives the original prompt and the dimensions diagnosed in the first phase, injects precise parameters and criteria into each dimension, and generates a structured and accurate prompt. 
For the AI-scaffolded optimizer, it receives the same information as the AI-completed optimizer. However, it converts the missing dimensions into clarifying questions and three possible options based on the user’s current prompt. It also allows participants to fill in other options not provided.

\textit{\textbf{(3) Live-editing phase.}}
Given the evolving nature of creative intentions \cite{BridgingGulf2024subramonyam, MetacognitiveDemand2024tankelevitch}, we incorporated a live-editing phase to address new underspecification during iterative prompt refinement, as in prior prompt-refinement systems \cite{PromptCrafter2023baek, Promptify2023brade, Promptcharm2024wang}.
As participants revise the optimized prompt, the optimizer checks new or changed text in real time for underspecified dimensions.
Both optimizers follow the same diagnosis procedure, filtering out previously addressed dimensions and selecting one remaining dimension for intervention. If none remains, no further suggestion or question is provided.
The optimizers reuse their respective instruction prompts from the suggestion phase: The AI-completed optimizer gives direct recommendations, and the AI-scaffolded optimizer asks clarifying questions with three options.
Throughout live editing, users’ original and manually modified content is preserved.

\subsection{Task}
We chose conceptual design \cite{ConceptualDesign} because it is common in HCI co-creation research \cite{AIdeation2025wang, Creativeconnect2024choi, DesigningwithAI2023chiou, AIforCreativity2026li} and supports visual expression of ideas.
In every condition, participants completed the same open-ended task, “Design your Ideal Cabin,” with instructions to express their ideas freely.
They chose 5 of 8 creative angles: front exterior, backyard, bedroom, study room, living room, dining room, kitchen, and balcony. 
Each selected angle corresponded to a separate image-creation session. Within each session, participants could iterate over multiple generation rounds before selecting one final image.
Appendix \ref{app:task-instruction} provides the full task instructions.

\subsection{Participants}

We recruited 66 participants from the local community through snowball sampling, with advertisements on public social media channels and in community groups. We excluded design majors and people working in design-related professions to limit the influence of formal training or professional experience on task performance. We applied no other occupation-based eligibility criteria. Participants were also required to have prior experience using LLMs, ensuring basic familiarity with interacting with GenAI through natural-language prompts.
Eligible participants were randomly assigned to one of three experimental conditions (\(n = 22\) per condition).

Participants were 20--30 years old (\(M=24.11\), \(SD=2.49\)). 50 identified as female, 15 as male, and 1 as non-binary or third gender. 23 had completed high school or a diploma, 40 held bachelor's degrees, and 3 held master's degrees. 34 used LLM-based chat tools daily or almost daily, 24 a few times per week, 7 a few times per month, and 1 a few times per year. One-way ANOVAs detected no significant between-condition differences in age (\(F(2,63)=0.04\), \(p=.963\)), education (\(F(2,63)=0.63\), \(p=.533\)), or LLM-use frequency (\(F(2,63)=1.37\), \(p=.261\)).

We paid participants the local-currency equivalent of US\$9.50 per hour, prorated by participation time. The study was approved by the Institutional Review Board (IRB) at the authors' university.

\subsection{Procedure}

The study ran remotely on Zoom and lasted about 80 minutes. The experimenter introduced the study and helped participants set up screen sharing. Participants were told that screen sharing was solely for recording task progress. Once the study began, the experimenter turned off their camera and left the shared screen view.

\textit{\textbf{(1) Consent and Pre-study Survey.}}
Participants read a study overview, provided informed consent, and reported their demographics and prior use of LLMs and T2I models.

\textit{\textbf{(2) Introduction and Warm-Up.}}
The experimenter showed a short video tutorial on using the system.
Participants then practiced using the system through a warm-up design task on a different topic.

\textit{\textbf{(3) Main Task.}}
After the warm-up, participants used the system to generate images of their ideal cabins from the 5 creative angles they chose.
They could iterate on their images until satisfied.
After generation, they selected 5 images (each from one creative angle) as their final design outcomes.
The main task was limited to 50 minutes.

\textit{\textbf{(4) Post-study Survey and Interview.}}
After the main task, participants completed a questionnaire about the co-creation process. Those who volunteered then took part in a follow-up Zoom interview.

\subsection{Measurement}
We used surveys, system logs, and qualitative responses to address the three research questions. Table~\ref{tab:measure-analysis} maps the measures to their analyses.

\subsubsection{Self-reported Surveys (RQ1).}

Participants answered all post-task items on a 7-point Likert-type scale. We averaged each measure's item responses to form a composite score. Appendix~\ref{app:surveys} provides the full instrument.

\begin{itemize}
    \item \textit{(1) Perceived articulation effectiveness} captured how clearly and fully participants felt they expressed their design intentions to the T2I model. We adapted four items from interpersonal communication measures \cite{InterpersonalCommunicationInventory1971bienvenu, FeelingHeard2023roos, InterpersonalCommunicationSatisfaction2010rubin} (\(\alpha=.863\)).
    \item \textit{(2) Perceived workload} comprised three task-relevant NASA Task Load Index (NASA-TLX) dimensions: mental demand, effort, and frustration \cite{NASA-TLX} (\(\alpha=.827\)).
    \item \textit{(3) Sense of control} captured how much participants felt they directed the system's creative actions and influenced the interaction through their intentions and actions. We adapted three items from \cite{AIGhostwriter2024draxler} (\(\alpha=.904\)).
    \item \textit{(4) Ownership} captured how much participants felt they authored the resulting design. We adapted three items from \cite{TimingMatters2025qin} (\(\alpha=.791\)).
\end{itemize}

\subsubsection{System Logs (RQ2)}

We logged participants' interactions with the system to characterize iterative
image creation. A round comprised one user-authored prompt submission followed by one generated image. For each participant, we measured iteration as the \textit{(1) average number of rounds per creative-angle session} and extended refinement as the \textit{(2) number of sessions with at least seven rounds}. We chose seven because prior work found that most gains occurred in the first six iterations, with diminishing gains thereafter \cite{7-roundIteration2025trinh, 7-roundInteraction2023zhu}.

To characterize engagement in prompt construction, we divided two participant-level totals by the number of generation rounds. For \textit{(3) average number of words edited}, we counted words in original prompts, edits to optimizer suggestions, and scaffold inputs, where applicable. For \textit{(4) average prompt-writing time}, we tracked the time spent on writing original prompts and interacting with the optimizer, where applicable.

To further characterize users’ textual contributions during prompt refinement, we also examined the \textit{(5) average number of words edited beyond the original prompt input} per generation round in both optimizer conditions and the \textit{(6) custom-input rate}, which is defined as the proportion of their optimizer invocations in which they provided a free-text response to a scaffold question in the AI-scaffolded condition, as exploratory measures (see Table \ref{tab:behavioral-editing-measures} in Appendix \ref{app:statistical-summary} for details).

\paragraph{Treatment-fidelity check.}
We compared optimizer usage rates and the number of optimizer invocations per participant across the two optimizer conditions. Neither comparison was statistically significant (both \(p>.05\)). Appendix~\ref{app:treatment-fidelity} reports the test statistics.

\subsubsection{Prompting Strategies (RQ2)}

We coded original user-authored prompts to examine how participants expressed and revised design intentions and how their prompting strategies related to optimizer use. Table~\ref{tab:interaction-codebook} lists the codes, and Section~\ref{sec:qualitative-coding} describes codebook development and reliability.

\begin{table*}[t]
  \caption{Codebook for participants' prompting strategies during iterative image creation with GenAI.}
  \label{tab:interaction-codebook}
  \centering
  \small
  \begin{tabular}{@{}p{0.12\textwidth}p{0.53\textwidth}p{0.25\textwidth}@{}}
    \toprule
    \textbf{Code} & \textbf{Definition} & \textbf{Example} \\
    \midrule

    \texttt{INIT} &
    Establishes a new image, scene, room, or generation goal. &
    \textit{``create a backyard for this cabin''} \\

    \texttt{ADD} &
    Adds an object, person, environmental feature, or new attribute. &
    \textit{``add more indoor plants beside the window''} \\

    \texttt{REMOVE} &
    Removes existing content or reduces the amount of an existing element. &
    \textit{``remove the tree in front of the house''} \\

    \texttt{REPLACE} &
    Substitutes an existing element with a specified new element. &
    \textit{``replace the wolves with cute ducks''} \\

    \texttt{MODIFY} &
    Alters an existing element's visual attributes or spatial presentation, including color, material, lighting, size, quantity, texture, style, mood, position, orientation, viewpoint, layout, occlusion, or spatial relations. &
    \textit{``make the wood lighter and move the chair beside the window''} \\

    \texttt{CONTROL} &
    Imposes constraints on the generated result or requests the retention or matching of existing qualities, including must/must-not requirements, corrections, consistency, and preservation requests. &
    \textit{``keep the warm lighting and make sure the chair does not block the door''} \\

    \texttt{RECONCEIVE} &
    Redirects the overall scene, room function, or design concept, rather than making a local edit. &
    \textit{``generate an outdoor open garden instead''} \\

    \texttt{EXPLORE} &
    Makes an open-ended, affective, or exploratory request without concrete, operational specifications. &
    \textit{``make the scene feel warm and fuzzy''} \\

    \bottomrule
  \end{tabular}
\Description{Three-column coding schema defining eight prompting behaviors and providing an example of each. INIT establishes a new image or generation goal; ADD introduces an object or attribute; REMOVE deletes or reduces an element; REPLACE substitutes one element for another; MODIFY changes visual or spatial properties; CONTROL imposes constraints or requests preservation of existing qualities; RECONCEIVE redirects the overall scene or concept; and EXPLORE expresses an open-ended affective request without concrete operational specifications.}
\end{table*}

\subsubsection{Creative Space of Co-creation Outcomes (RQ3)}

Following prior embedding-based assessments
\cite{Homogenization2024anderson, AIimageGenerators2025han},
we characterized the visual variation of the creative space represented
by the selected design images using two complementary measures,
\textit{creative originality} and \textit{creative diversity}
\cite{HumanCreativity2025kumar}.
Originality captures the local visual distinctiveness of individual designs relative to their nearest neighbors, whereas diversity captures the overall visual heterogeneity of designs within each condition.

We encoded each selected image \(i\) as a CLIP ViT-L/14 visual embedding \(\mathbf{v}_i\) and used cosine distance:
\[
d(i,j)=1-\frac{\mathbf{v}_i\cdot\mathbf{v}_j}
{\|\mathbf{v}_i\|\|\mathbf{v}_j\|}.
\]
To account for visual variation across creative angles, we compared only images from the same creative-angle session.

\paragraph{(1) Creative originality.}
Let \(s_i\), \(c_i\), and \(u_i\) denote the session, condition, and participant associated with image \(i\). We compared \(i\) with images from other participants in the same session and condition:
\[
\mathcal{C}(i)=\{j:s_j=s_i,\ c_j=c_i,\ u_j\neq u_i\}.
\]
Let \(k_i=\min(3,|\mathcal{C}(i)|)\) and \(\mathcal{N}_{k_i}(i)\) be the \(k_i\) nearest images by cosine distance. Image-level originality was
\[
O(i)=\frac{1}{k_i}\sum_{j\in\mathcal{N}_{k_i}(i)}d(i,j).
\]
Higher values indicate greater local visual distinctiveness within the condition and session. Because we assigned conditions at the participant level, we averaged image-level scores over each participant \(u\)'s five selected images \(I_u\):
\[
O_{\mathrm{raw}}(u)=\frac{1}{|I_u|}\sum_{i\in I_u}O(i).
\]

We coded each image's rendering medium \(m_i\) as \textit{photorealistic render} or \textit{illustrative} (Appendix~\ref{app:rendering-media}) and calculated each participant's illustrative proportion:
\[
R(u)=\frac{1}{|I_u|}\sum_{i\in I_u}
\mathbb{I}(m_i=\text{illustrative}).
\]
We fit a linear model with Baseline as the reference condition to estimate the rendering-medium effect conditional on experimental condition:
\[
\begin{aligned}
O_{\mathrm{raw}}(u)
&=\beta_0
+\sum_{c\neq\text{Baseline}}\beta_c\mathbb{I}(c_u=c)\\
&\quad+\gamma R(u)+\epsilon_u,
\end{aligned}
\]
where \(c_u\) is participant \(u\)'s condition. We adjusted participant scores to the sample-wide mean illustrative proportion \(\bar R\), then averaged them by condition:
\[
\begin{aligned}
\widetilde{O}(u)
&=O_{\mathrm{raw}}(u)-\widehat{\gamma}(R(u)-\bar R),\\
O(c)&=\frac{1}{|U_c|}\sum_{u\in U_c}\widetilde{O}(u),
\end{aligned}
\]
where \(U_c\) is the set of participants assigned to \(c\), and \(O(c)\) is the descriptive estimate for that condition.

\paragraph{(2) Creative diversity.}
For condition \(c\) and session \(s\), let \(I_{c,s}=\{i:c_i=c,\ s_i=s\}\) and let \(P_{c,s}=\{(i,j):i,j\in I_{c,s},\ i<j\}\) be the set of unordered image pairs.\footnote{All condition--session sets contained at least two selected images.} We classified each pair's rendering medium \(Q_{ij}\) using its two image-level codes: photorealistic--photorealistic, photorealistic--illustrative, or illustrative--illustrative. We fit a pair-level linear model to estimate rendering-medium-pair effects conditional on condition and session:
\[
\begin{aligned}
d(i,j)
&=\alpha_0+\sum_{c\neq\text{Baseline}}\alpha_c\mathbb{I}(c_i=c)\\
&\quad+\sum_{q\neq\mathrm{PP}}\eta_q\mathbb{I}(Q_{ij}=q)\\
&\quad+\sum_{s'\neq s_0}\delta_{s'}\mathbb{I}(s_i=s')
+\epsilon_{ij},
\end{aligned}
\]
with Baseline, photorealistic--photorealistic (\(\mathrm{PP}\)), and \(s_0\) as the reference condition, pair category, and session. We adjusted distances to the \(\mathrm{PP}\) reference level by subtracting only the fitted rendering-medium-pair component:
\[
\widetilde{d}(i,j)=d(i,j)-
\sum_{q\neq\mathrm{PP}}\widehat{\eta}_q\mathbb{I}(Q_{ij}=q).
\]
We calculated session-level diversity as the mean adjusted distance over the pairs and averaged these estimates equally across the sessions \(\mathcal{S}_c\) represented in condition \(c\):
\[
\begin{aligned}
D_{\mathrm{within}}(c,s)
&=\frac{1}{|P_{c,s}|}\sum_{(i,j)\in P_{c,s}}\widetilde{d}(i,j),\\
D_{\mathrm{within}}(c)
&=\frac{1}{|\mathcal{S}_c|}\sum_{s\in\mathcal{S}_c}
D_{\mathrm{within}}(c,s).
\end{aligned}
\]
Higher values indicate greater visual dissimilarity among designs within a condition and session. Equal weighting kept sessions with more image pairs from contributing more to the condition-level estimate.

\subsubsection{Open-ended Questions and Interview Scripts}
We used open-ended survey responses and follow-up semi-structured interviews to examine participants' accounts of their thinking during the design task. All participants completed the open-ended questions and received an interview invitation. 48 participants opted in (15 Baseline, 18 AI-completed, and 15 AI-scaffolded). 
Interviews lasted approximately 20 minutes and were audio-recorded and transcribed with consent.

\subsection{Data Analysis}

\subsubsection{Analysis of Participant-Level Quantitative Outcomes.}

For survey and system-log outcomes, we used one-way ANOVA with Tukey post hoc tests when normality and equal variance assumptions held. With normality and unequal variances, we used Welch's ANOVA with Games--Howell post hoc tests. For non-normal data, we used Kruskal--Wallis \(H\) tests with Dunn post hoc tests and Bonferroni correction. We set \(\alpha=.05\).

\subsubsection{Analysis of Creative-Space Outcomes.}

For originality, we used a permutation-calibrated Kruskal--Wallis $H$ test with 10{,}000 participant-level label permutations. At each permutation, we recomputed the condition-specific comparison sets, nearest neighbors, image-level originality scores, participant-level means, and rendering-medium adjustment before recalculating $H$. This preserved the dependence of each image's originality score on the condition labels of other images in the same session. We used permutation-calibrated Dunn tests for the three pairwise comparisons, with Bonferroni correction.

For diversity, we conducted three planned, two-sided participant-level label-permutation comparisons using 10{,}000 permutations. In each permutation, we rebuilt within-condition image pairs, refit the pair-level model with rendering-medium pair and session, recomputed session-level means and equally weighted condition-level diversity estimates, and recalculated the contrasts. We applied a Bonferroni correction to the three comparisons.

\subsubsection{Exploratory Analyses of Factors Associated with Ownership.}

To explore factors associated with perceived ownership beyond condition differences, we ran partial Spearman correlations among survey and system-log measures, adjusting for condition with Baseline as the reference. We controlled the false discovery rate across the tested associations with the Benjamini--Hochberg procedure.

Guided by the correlation results and literature, we then estimated a beta regression model to examine the independent associations of the selected factors with ownership while adjusting for experimental condition and the other predictors. Beta regression does not assume normally distributed residuals and is appropriate for modeling bounded continuous outcomes. 
Because ownership was assessed on a 1--7 scale, we linearly rescaled scores using the theoretical endpoints and applied the Smithson--Verkuilen adjustment to place all values strictly within the open interval $(0,1)$.
This model enabled us to examine which selected factors remained independently associated with ownership in our sample.

\subsubsection{Qualitative Coding and Analysis.}\label{sec:qualitative-coding}

To characterize prompting strategies across conditions, we developed and inductively refined a multi-label coding scheme for participants' original prompts. Two researchers pilot-coded a purposive subset of sessions spanning all conditions and interaction stages. Through iterative comparison and discussion, they refined the code definitions, boundary cases, and examples, resulting in the final coding scheme shown in Table \ref{tab:interaction-codebook}.

A prompt could receive multiple codes when it contained multiple distinct actions, with one action label assigned to each segment.
One researcher first segmented and coded 25\% of the data. A second researcher then independently coded the same segments, yielding a Krippendorff’s alpha of 0.815 at the segment level.
They resolved disagreements through discussion, and one researcher applied the finalized scheme to the remaining data.

To examine associations between prompting strategies and optimizer use, we analyzed all original prompts from the AI-completed and AI-scaffolded conditions (\(N=552\)). For each of six interaction codes,\footnote{\texttt{RECONCEIVE} and \texttt{EXPLORE} were excluded from inferential models because of their low frequencies.}
we fit a logistic generalized estimating equation (GEE) model in each condition, predicting code presence from optimizer use. We clustered prompts by participant with an exchangeable working correlation and used the Mancl--DeRouen bias-reduced sandwich covariance estimator to reduce small-sample bias in standard errors with 22 participant clusters per condition \cite{GEE2001mancl}. Odds ratios represent population-average associations. We applied Benjamini--Hochberg correction across the six models within each condition and treated FDR-adjusted \(q<.05\) as statistically significant.

We described changes in prompting strategies across turns within each condition. For multi-label prompts, we assigned one primary action using the rule in Appendix~\ref{app:primary-action-selection}. We analyzed Turns 1--3 because 261 of 330 sequences (79.1\%) ended within three turns, and later turns had fewer and increasingly uneven counts across conditions. Within each condition, we counted identical ordered paths of primary actions and plotted transition flows with widths proportional to their frequencies.

\subsubsection{Thematic Analysis of Open-Ended Responses and Interview Data.}

We used reflexive thematic analysis \citep{thematicTheory} for open-ended responses and semi-structured interview data. Two researchers independently familiarized themselves with the data and generated preliminary codes. Through iterative discussions, they examined their assumptions and divergent interpretations to refine codes, develop higher-level themes, and clarify theme boundaries.

\aptLtoX{\begin{table*}[h]
  \centering
   \caption{Measures and analyses.}
  \label{tab:measure-analysis}
  \scriptsize
  \setlength{\tabcolsep}{3pt}
  \renewcommand{\arraystretch}{1.16}
  \begin{tabular}{@{}p{.19\textwidth}p{.36\textwidth}p{.13\textwidth}p{.29\textwidth}@{}}
    \toprule
    \textbf{Construct / Variable} & \textbf{Measurement Method}
      & \textbf{Unit of Analysis} & \textbf{Analysis} \\
    \midrule
    \multicolumn{4}{@{}l}{\textit{\textbf{RQ1: Co-creation perceptions}}} \\
    Articulation effectiveness
      & Post-task survey
      & Participant & Kruskal--Wallis \\
    Workload
      & Post-task survey
      & Participant & one-way ANOVA \\
    Sense of control
      & Post-task survey
      & Participant & Kruskal--Wallis \\
    Ownership
      & Post-task survey
      & Participant & Kruskal--Wallis; exploratory partial Spearman and beta regression \\
    \midrule
    \multicolumn{4}{@{}l}{\textit{\textbf{RQ2: Interaction behaviors and prompting strategies}}} \\
    Average interaction rounds per session
      & System log
      & Participant & Welch ANOVA \\
    Sessions with $\geq7$ rounds
      & System log
      & Participant & Kruskal--Wallis \\
    Average words edited per generation round
      & System log
      & Participant
      & Kruskal--Wallis \\
    Average prompt-writing time per generation round
      & System log
      & Participant
      & Kruskal--Wallis \\
    Prompting strategies
      & Multi-label coding of 8 strategies
      & Prompt & Condition-specific logistic GEE \\
    \midrule
    \multicolumn{4}{@{}l}{\textit{\textbf{RQ3: Creative space of co-creation outcomes}}} \\
    Creative originality
      & CLIP ViT-L/14 originality score
      & Participant & Permutation-calibrated Kruskal--Wallis \\
    Creative diversity
      & CLIP ViT-L/14 diversity score
      & Condition & Participant-label permutation \\
    \midrule
    \multicolumn{4}{@{}l}{\textit{\textbf{Qualitative evidence across RQs}}} \\
    Open-ended responses and interviews
      & Post-task open-ended responses and semi-structured interviews
      & Response/transcript & Thematic analysis \\
    \bottomrule
    \multicolumn{4}{@{}p{0.97\textwidth}@{}}{\textit{Note.} Appendix~\ref{app:statistical-summary} (Table~\ref{tab:behavioral-editing-measures}) reports the methods and results for the exploratory measures of the (5) average number of words edited beyond the original prompt input per round and the (6) custom-input rate.} \\
  \end{tabular}
\Description{Four columns link each study measure to its measurement method, unit of analysis, and statistical analysis. Post-task surveys measure articulation effectiveness, workload, control, and ownership at the participant level. System logs capture round counts, words edited, and prompt-writing time, while eight prompting strategies are coded at the prompt level. Visual embeddings measure originality at the participant level and diversity at the condition level, using permutation-based tests. Open-ended responses and 48 interviews are analyzed thematically. A note directs readers to Table 13 for two exploratory editing measures.}
\end{table*}}{\begin{table*}[h]
  \centering
  \caption{Measures and analyses.}
 \Description{Four columns link each study measure to its measurement method, unit of analysis, and statistical analysis. Post-task surveys measure articulation effectiveness, workload, control, and ownership at the participant level. System logs capture round counts, words edited, and prompt-writing time, while eight prompting strategies are coded at the prompt level. Visual embeddings measure originality at the participant level and diversity at the condition level, using permutation-based tests. Open-ended responses and 48 interviews are analyzed thematically. A note directs readers to Table 13 for two exploratory editing measures.}
  \label{tab:measure-analysis}
  \scriptsize
  \setlength{\tabcolsep}{3pt}
  \renewcommand{\arraystretch}{1.16}
  \begin{tabular}{@{}p{.19\textwidth}p{\dimexpr.39\textwidth-6\tabcolsep\relax}p{.13\textwidth}p{.29\textwidth}@{}}
    \toprule
    \textbf{Construct / Variable} & \textbf{Measurement Method}
      & \textbf{Unit of Analysis} & \textbf{Analysis} \\
    \midrule
    \multicolumn{4}{@{}l}{\textit{\textbf{RQ1: Co-creation perceptions}}} \\
    Articulation effectiveness
      & Post-task survey
      & Participant & Kruskal--Wallis \\
    Workload
      & Post-task survey
      & Participant & one-way ANOVA \\
    Sense of control
      & Post-task survey
      & Participant & Kruskal--Wallis \\
    Ownership
      & Post-task survey
      & Participant & Kruskal--Wallis; exploratory partial Spearman and beta regression \\
    \midrule
    \multicolumn{4}{@{}l}{\textit{\textbf{RQ2: Interaction behaviors and prompting strategies}}} \\
    Average interaction rounds per session
      & System log
      & Participant & Welch ANOVA \\
    Sessions with $\geq7$ rounds
      & System log
      & Participant & Kruskal--Wallis \\
    Average words edited per generation round
      & System log
      & Participant
      & Kruskal--Wallis \\
    Average prompt-writing time per generation round
      & System log
      & Participant
      & Kruskal--Wallis \\
    Prompting strategies
      & Multi-label coding of 8 strategies
      & Prompt & Condition-specific logistic GEE \\
    \midrule
    \multicolumn{4}{@{}l}{\textit{\textbf{RQ3: Creative space of co-creation outcomes}}} \\
    Creative originality
      & CLIP ViT-L/14 originality score
      & Participant & Permutation-calibrated Kruskal--Wallis \\
    Creative diversity
      & CLIP ViT-L/14 diversity score
      & Condition & Participant-label permutation \\
    \midrule
    \multicolumn{4}{@{}l}{\textit{\textbf{Qualitative evidence across RQs}}} \\
    Open-ended responses and interviews
      & \raggedright Post-task open-ended responses and semi-structured interviews
      & Response/transcript & Thematic analysis \\
    \bottomrule
  \end{tabular}
  \begin{flushleft}
    \textit{Note.} Appendix~\ref{app:statistical-summary}
    (Table~\ref{tab:behavioral-editing-measures}) reports the methods
    and results for the exploratory measures of the (5) average number of words edited beyond the original prompt input per round and the (6) custom-input rate.
  \end{flushleft}
\end{table*}}

%% file: SECTIONS/4-Result.tex
\section{Results}

This section presents the primary findings of our study, organized by the research questions.
We demonstrate the impact of different AI-based prompt refinement on participants' perceptions (RQ1) and interaction behaviors (RQ2) during the human-GenAI image co-creation. Subsequently, we also explore how such support influences the creative space of co-creation outcomes (RQ3).
The full statistical summary of the quantitative measures in our study can be found in Appendix \ref{app:statistical-summary}.

In the presentation of qualitative data, participants are denoted
using the format $P x_{y}$, where $x$ is the participant number and $y$ is
the experimental condition: $C$ for the AI-completed condition, $S$ for the AI-scaffolded condition,  and $B$ for the Baseline condition.
For each qualitative finding, $I$ and $Q$ report the number of participants who supported the finding out of those with interview and open-ended questionnaire data respectively.

\subsection{RQ1: Co-creation Perceptions}\label{sec:perceptions}
\begin{figure}[t]
  \centering
  \includegraphics[width=0.48\textwidth]{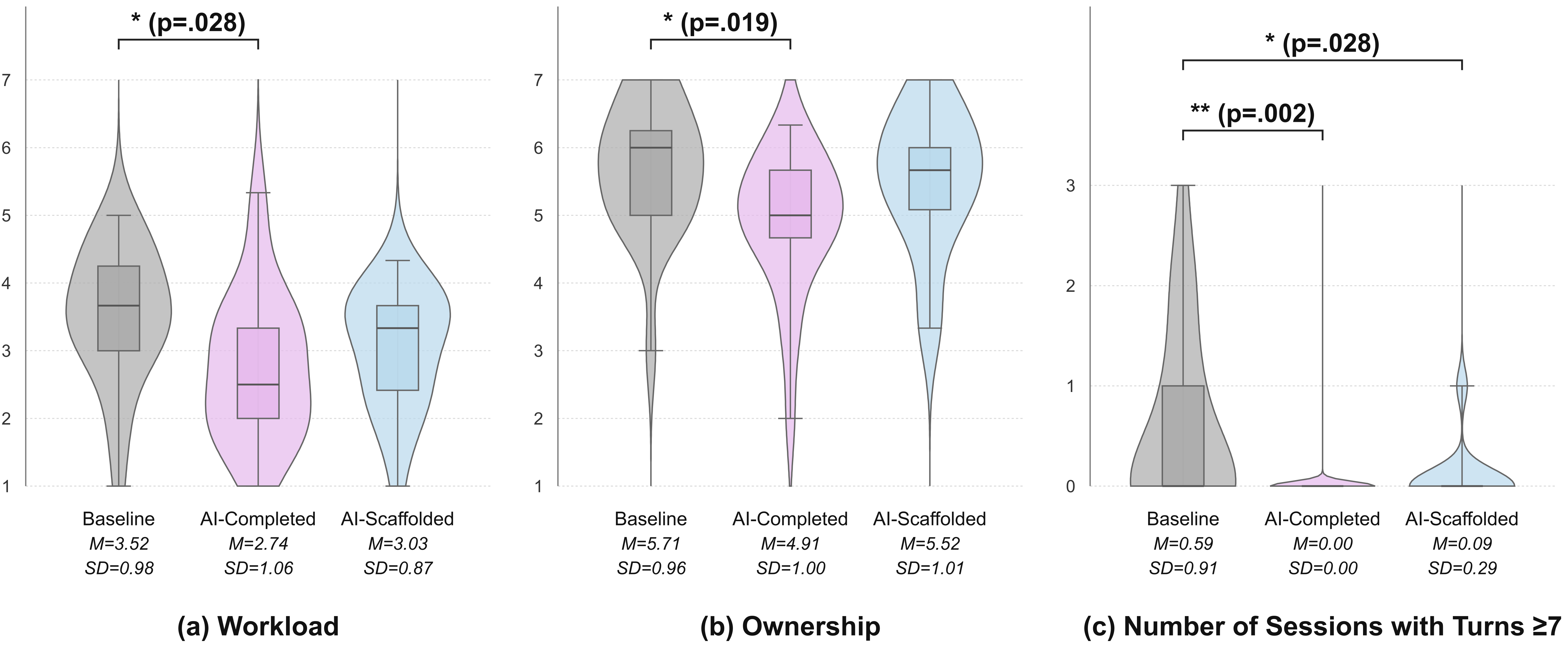}
  \caption{Distributions of (a) workload, (b) ownership and (c) the number of sessions with $\geq 7$ rounds across the Baseline, AI-Completed, and AI-Scaffolded conditions. Violin plots show the distribution of participant-level values; overlaid boxplots show the median and interquartile range, with whiskers indicating the observed range. Means (\emph{M}) and standard deviations (\emph{SD}) are displayed below each condition. Brackets indicate significant pairwise post-hoc comparisons only; * $p<.05$, ** $p<.01$.}
  \label{fig:condition-outcomes}
  \Description{Three violin plots with embedded boxplots compare participant-level outcomes across conditions. In Baseline, AI-completed, and AI-scaffolded order, mean workload in panel (a) is 3.52, 2.74, and 3.03, and mean ownership in panel (b) is 5.71, 4.91, and 5.52. For both outcomes, the only significant pairwise difference is between Baseline and AI-completed. In panel (c), the mean numbers of sessions with at least seven rounds are 0.59, 0.00, and 0.09. The Baseline distribution reaches three such sessions per participant, AI-completed stays at zero, and AI-scaffolded reaches one. Baseline is significantly higher than both optimizer conditions.}
\end{figure}

\subsubsection{AI-completed optimizer decreased the perceived workload needed in the task.}

A one-way ANOVA revealed a significant effect of condition on \textit{workload}, $F(2,63)=3.54$, $p=.035$, $\eta^2=.10$. As shown in Figure \ref{fig:condition-outcomes} (a), participants using the AI-completed optimizer reported lower workload ($M=2.74$, $SD=1.06$) than those in the Baseline condition ($M=3.52$, $SD=.98$), as confirmed by Tukey's HSD test, $p=.028$. The differences between the Baseline and AI-scaffolded conditions ($p=.232$), and between the AI-completed and AI-scaffolded conditions ($p=.592$), were not significant.

\noindent\textbf{Qualitative findings about workload:}
Participants in the AI-completed condition described the optimizer as reducing the load required to translate broad visual intentions into detailed, model-legible instructions ($I = 10/18$, $Q = 8/22$). 
Rather than searching for appropriate wording or specifying every design detail themselves, they could focus on imagining and evaluating the desired design. As $P24_{C}$ noted, \textit{``[This tool] allows me to use less brain power.''} Similarly, $P41_{C}$ explained that the optimizer \textit{``removed a lot of barriers,''} allowing more energy to be spent \textit{``actually imagining the cabin itself rather than thinking what the correct words are.''}

\subsubsection{Participants in the AI-completed condition felt a lower sense of ownership.}\label{sec:AIcompleted-ownership}

The Kruskal--Wallis test revealed a significant effect of condition on \textit{ownership} of the design, $H(2)=8.43$, $p=.015$, $\epsilon^2=.10$. Participants in the AI-completed condition reported lower ownership scores ($M=4.91$, $SD=1.00$) than those in the Baseline condition ($M=5.71$, $SD=0.96$), as confirmed by Dunn's test with Bonferroni adjustment, $z=2.73$, $p=.019$ (see Figure \ref{fig:condition-outcomes} (b)). Ownership did not differ significantly between the Baseline and AI-scaffolded conditions ($p=1.000$) or between the AI-completed and AI-scaffolded conditions ($p=.079$).

\noindent\textbf{Qualitative findings about ownership:}
Participants in the AI-completed condition often attributed their lower ownership to the optimizer introducing details they had not specified ($I = 10/18$, $Q = 13/22$). 
For example, $P26_{C}$ remarked that \textit{``the AI made a lot of the other decisions \ldots that I didn't really specify.''} Participants also distinguished between retaining the ability to edit the prompt and feeling ownership of its content. As $P30_{C}$ explained, \textit{``Although I can modify what the AI optimized, it feels like I have been influenced by the improved version and just went along with it.''}

During the interviews, two participants in the AI-completed condition even envisioned a more participatory form of optimization, in which the system would ask questions or seek approval before revising the prompt. $P23_{C}$, for instance, suggested that the optimizer \textit{``shouldn't author the prompt,''} but instead ask questions that would help the user revise it.
Similarly, $P26_{C}$ mentioned that the optimizer should ask her for permission before the changes, saying through this she could \textit{``think about that decision, and then I could either agree with it or change it up.''}

\subsubsection{No significant difference in articulation effectiveness and control among the three groups.}

The Kruskal--Wallis test results showed no significant differences among the three groups in perceived \textit{articulation effectiveness}, $H(2) = 0.005$, $p = .997$ (Baseline: $M = 5.72$, $SD = 0.79$; AI-completed: $M = 5.74$, $SD = 0.74$; AI-scaffolded: $M = 5.65$, $SD = 0.90$), or \textit{sense of control} during the process, $H(2) = 0.298$, $p = .862$ (Baseline: $M = 5.83$, $SD = 0.97$; AI-completed: $M = 5.50$, $SD = 1.37$; AI-scaffolded: $M = 5.76$, $SD = 0.81$). Scores were relatively high across all conditions.

\noindent\textbf{Qualitative findings about intention articulation:}
Baseline participants described articulating their intentions through iterative generation and revision ($I = 15/15$, $Q = 17/22$). They used generated images to externalize tentative ideas, assess the results, and refine subsequent prompts. As $P22_{B}$ noted, \textit{``I can visualize the concept I had and see how it looks, then decide to refine it instead of visualizing it in my head.''} Earlier outputs also served as visual references for subsequent generations. As $P16_{B}$ explained, \textit{``The tool itself helped express my idea by allowing me to reference images.''}
However, participants also reported difficulty finding sufficiently specific or professional vocabulary and correcting unsatisfactory outputs ($I = 10/15$, $Q = 7/22$). $P6_{B}$ explained that users need \textit{``specific or professional words''} to express intentions to GenAI correctly.

Participants in both optimizer conditions described the tools as helping them convert vague imagery into more explicit specifications (AI-completed: $I = 16/18$, $Q = 19/22$; AI-scaffolded: $I = 14/15$, $Q = 21/22$). They highlighted support in articulating dimensions such as layout and lighting, as well as more structured wording. 
For example, $P34_{C}$ said that the tool helped articulate \textit{``the details \ldots e.g., layout, lighting.''} 
$P64_{S}$ said the optimizer offered \textit{``narrowed-down suggestions''}
and enabled her to \textit{``develop clearer visions and more concrete goals.''}
AI-scaffolded participants additionally described drawing on the provided options while adding their own details. As $P55_{S}$ explained, \textit{``[the options] partially echo what I want,''} after which they entered additional details in the free-text field.

\noindent\textbf{Qualitative findings about sense of control:}
Participants in both optimizer conditions generally attributed their retained sense of control to their ability to review, edit, accept, or reject optimized prompts (AI-completed: $I = 10/18$, $Q = 6/22$; AI-scaffolded: $I = 11/15$, $Q = 9/22$). As $P29_{C}$ noted, \textit{``I can still control which of the suggestions I accept and which \ldots reject.''} Similarly, $P65_{S}$ emphasized, \textit{``The AI tool provided options for which I could consider, but I ultimately made the design decision.''}

\subsubsection{Condition differences and articulation effectiveness were associated with ownership}

Partial Spearman correlations showed that articulation effectiveness was positively associated with ownership ($\rho = .493$, $p < .001$), as was control ($\rho = .478$, $p < .001$). Perceived workload was not significantly associated with ownership ($\rho = .044$, $p = .970$). Similarly, none of the three system-log measures showed a significant association with ownership: the average number of words edited ($\rho = .005$, $p = .970$), average prompt-writing time ($\rho = .029$, $p = .970$), or average interaction rounds per session ($\rho = -.005$, $p = .970$).
Thus, beyond between-condition differences, participants who reported greater \textit{articulation effectiveness} and \textit{control} also tended to report greater ownership, whereas perceived workload and the three system-log measures were not associated with ownership.

Guided by these correlations and prior studies of AI-assisted writing \cite{LongerPrompts2025joshi, AIGhostwriter2024draxler, HowPromptingEditingOwnership2026pennanen} and intent communication \cite{IntentFlow2025kim}, we examined factors associated with ownership. 
We estimated a beta regression model predicting \textit{ownership} from \textit{condition}, \textit{articulation effectiveness}, and \textit{control}.
The overall model fit (see Table \ref{tab:ownership-beta-regression}) was significant, $\chi^2(4) = 28.43$, $p < .001$. Relative to the Baseline condition, participants in the AI-completed condition reported lower ownership after adjusting for articulation effectiveness and control ($b = -0.836$, $SE = 0.233$, $z = -3.59$, $p < .001$). The difference between the AI-scaffolded and Baseline conditions was not significant ($b = -0.341$, $SE = 0.233$, $z = -1.47$, $p = .143$).

\textit{Articulation effectiveness} showed a significant positive adjusted association with ownership ($b = 0.376$, $SE = 0.121$, $z = 3.10$, $p = .002$). Control did not show a significant independent association with ownership after adjusting for condition and articulation effectiveness ($b = 0.154$, $SE = 0.092$, $z = 1.68$, $p = .093$). Together, these results indicate that articulation effectiveness, but not control, remained independently associated with ownership in this model.
Multicollinearity diagnostics did not indicate problematic collinearity, with VIFs ranging from 1.245 to 1.363, tolerances ranging from .733 to .803, and a maximum condition index of 1.796.

\begin{table*}[ht]
\centering
\caption{Beta regression predicting perceived ownership. Coefficients are estimated on the logit mean scale. \textbf{AI-completed} and \textbf{articulation effectiveness} were significant adjusted predictors of ownership. $^{*}p<.05$, $^{**}p<.01$, $^{***}p<.001$.}
\label{tab:ownership-beta-regression}
\small
\setlength{\tabcolsep}{2.5pt}
\renewcommand{\arraystretch}{1.12}

\begin{tabular*}{\textwidth}{@{\extracolsep{\fill}}lrrrrr@{}}
\toprule
\textbf{Predictor} & $b$ & $SE$ & $z$ & $p$ & \textbf{95\% CI} \\
\midrule

Intercept (Baseline)
& $-1.582$ & $0.673$ & $-2.351$
& $.019^{*}$ & $[-2.900, -0.263]$ \\

\textbf{AI-completed (vs. Baseline)}
& $\boldsymbol{-0.836}$ & $\boldsymbol{0.233}$
& $\boldsymbol{-3.589}$ & $\boldsymbol{<.001^{***}}$
& $\boldsymbol{[-1.293, -0.379]}$ \\

AI-scaffolded (vs. Baseline)
& $-0.341$ & $0.233$ & $-1.466$
& $.143$ & $[-0.798, 0.115]$ \\

\textbf{Articulation effectiveness}
& $\boldsymbol{0.376}$ & $\boldsymbol{0.121}$
& $\boldsymbol{3.101}$ & $\boldsymbol{.002^{**}}$
& $\boldsymbol{[0.138, 0.613]}$ \\

Sense of control
& $0.154$ & $0.092$ & $1.681$
& $.093$ & $[-0.026, 0.334]$ \\

\bottomrule
\end{tabular*}
\Description{Beta regression results predicting perceived ownership for 66 participants. Relative to Baseline, the AI-completed condition has a significant negative coefficient of -0.836, while the AI-scaffolded coefficient of -0.341 is not significant. Articulation effectiveness has a significant positive coefficient of 0.376, whereas sense of control is not independently significant. The overall likelihood-ratio test is significant, with chi-square equal to 28.427 and p less than .001.}
\begin{flushleft}
\footnotesize
\textit{Model fit:} $N=66$; log likelihood $=41.327$;
AIC $=-70.654$; BIC $=-57.516$;
LR $\chi^2(4)=28.427$, $p<.001$.
\end{flushleft}
\end{table*}

\subsection{RQ2: Interaction Behaviors and Prompting Strategies}

\subsubsection{Both optimizers decreased the number of extremely long interaction rounds.}
We examined differences in the \textit{average number of interaction rounds in each session} using Welch's one-way ANOVA. 
Although the omnibus test did not reach conventional statistical significance, 
the Baseline condition had a higher average number of rounds ($M=3.28$, $SD=1.52$) than the AI-completed condition ($M=2.45$, $SD=0.80$) and the AI-scaffolded condition ($M=2.56$, $SD=1.08$).

We further used a Kruskal--Wallis test to compare the \textit{number of sessions with $\geq7$ interaction rounds} \cite{7-roundIteration2025trinh, 7-roundInteraction2023zhu}. 
The effect of condition was significant, $H(2)=12.50$, $p=.002$, $\epsilon^2=.17$. As shown in Figure \ref{fig:condition-outcomes} (c), the Baseline condition had a higher mean number of such sessions ($M=0.59$, $SD=0.91$) than both the AI-completed ($M=0.00$, $SD=0.00$, $p=.002$) and AI-scaffolded conditions ($M=0.09$, $SD=0.29$, $p=.028$).

\noindent\textbf{Qualitative findings about the optimizer's effect on the design process:}
Participants in both optimizer conditions described the tools as helping them reach a clearer initial prompt and reducing the need for repeated revisions (AI-completed: $I = 11/18$, $Q = 12/22$; AI-scaffolded: $I = 9/15$, $Q = 6/22$). AI-completed participants emphasized receiving details at the outset. For example, $P29_{C}$ said that the optimizer \textit{``helps you specify \ldots the detail from the start so you don't have to keep making adjustments to the picture.''} Similarly, $P23_{C}$ explained, \textit{``Without the optimizer, I would keep on regenerating until I find something that I like, and it's taken me much longer to get there.''}

AI-scaffolded participants similarly described the questions and options as helping them clarify their intentions before generation. As $P50_{S}$ noted, the resulting image was \textit{``quite accurate to what I was kind of imagining the cabin to be.''} $P46_{S}$ likewise described that the optimizer \textit{``gives a specific direction,''} such that \textit{``the outcome can be clearer \ldots and it's more efficient.''}

\subsubsection{No significant differences in the number of words edited or prompt-writing time per generation round.}

The Kruskal--Wallis test results showed no significant differences among the three groups in the \textit{average number of words edited per generation round}, $H(2) = 1.005$, $p = .605$ (Baseline: $M = 28.50$, $SD = 17.28$; AI-completed: $M = 32.13$, $SD = 15.38$; AI-scaffolded: $M = 31.06$, $SD = 16.71$), or in the \textit{average prompt-writing time per generation round}, $H(2) = 5.166$, $p = .076$ (Baseline: $M = 59.78$ seconds, $SD = 35.16$; AI-completed: $M = 62.04$ seconds, $SD = 24.36$; AI-scaffolded: $M = 81.44$ seconds, $SD = 37.95$).

\subsubsection{Participants had preferences regarding optimizer use cases, and optimizer use was associated with different prompting actions across the two conditions.}

\begin{figure*}[t]
  \centering
  \includegraphics[width=\textwidth]{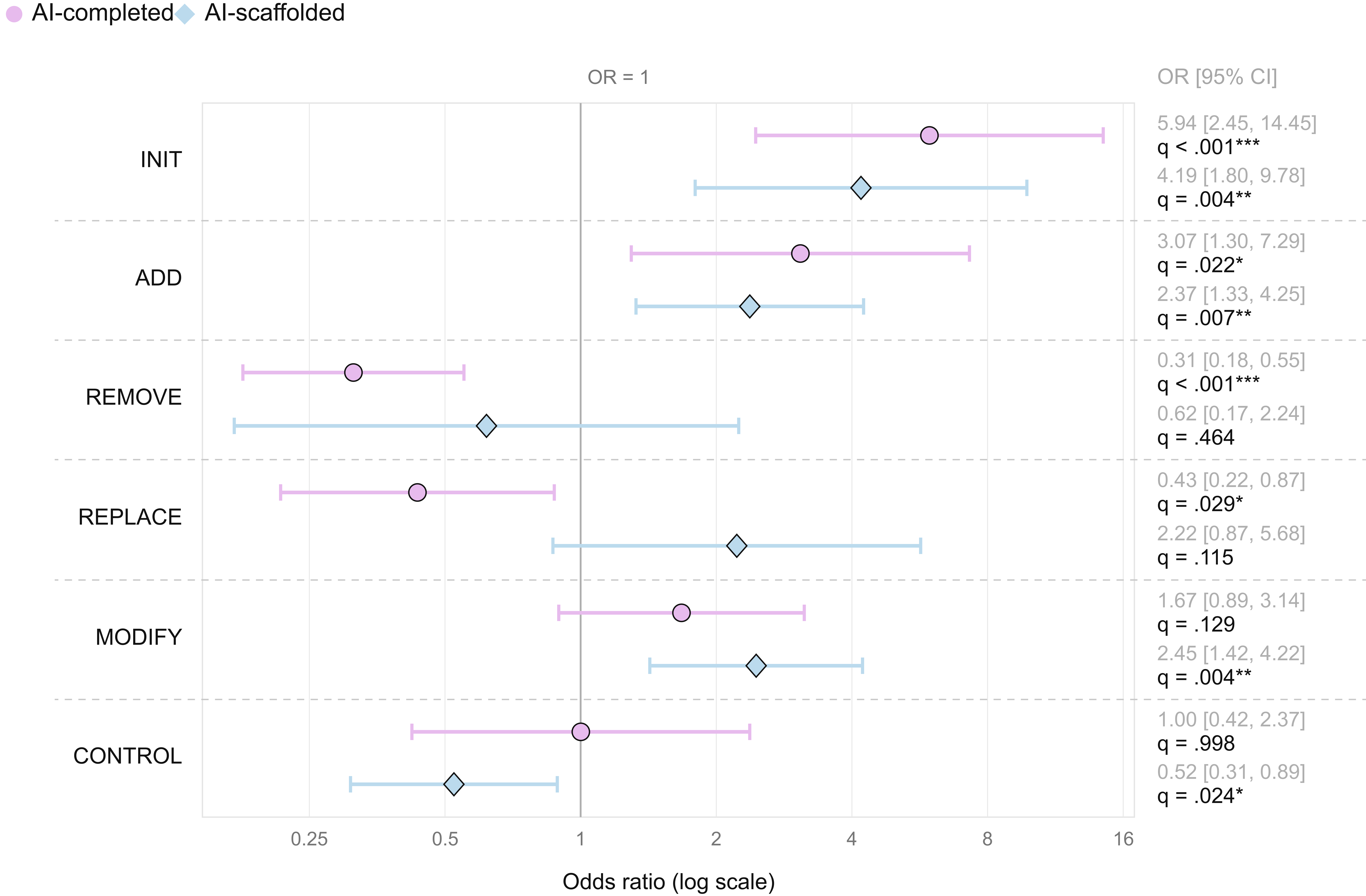}
\caption{\textbf{Prompting strategies associated with optimizer use across AI conditions.}
Forest plots show adjusted odds ratios (ORs) from within-condition GEE models for the AI-completed and AI-scaffolded conditions. 
Values at right report $\mathrm{OR}$ [95\% CI] and Benjamini--Hochberg adjusted $q$ values. Asterisks indicate statistical significance after correction: $^{*}q<.05$, $^{**}q<.01$, and $^{***}q<.001$.}
\label{fig:prompt-strategy-forest}
\Description{A forest plot compares the odds of six prompting strategies with and without optimizer use within each AI condition. Circles mark AI-completed and diamonds mark AI-scaffolded. The horizontal axis shows adjusted odds ratios on a logarithmic scale, with one as the reference. Horizontal bars show 95 percent confidence intervals, and the right column gives the intervals and adjusted q values. Optimizer use is associated with higher odds of INIT (5.94 and 4.19) and ADD (3.07 and 2.37) in AI-completed and AI-scaffolded, respectively. It is associated with lower odds of REMOVE (0.31) and REPLACE (0.43) in AI-completed, and with higher odds of MODIFY (2.45) and lower odds of CONTROL (0.52) in AI-scaffolded. The remaining intervals span one.}
\end{figure*}

Figure~\ref{fig:prompt-strategy-forest} summarizes the GEE results.
Across both the AI-completed and AI-scaffolded conditions, optimizer-used prompts were more likely to include INIT and ADD actions.
In the AI-completed condition, optimizer use was positively associated with INIT (\(\beta=1.78\), \(\mathrm{OR}=5.94\), \(q<.001\)) and ADD (\(\beta=1.12\), \(\mathrm{OR}=3.07\), \(q=.022\)).
In the AI-scaffolded condition, the corresponding positive associations were also significant for INIT (\(\beta=1.43\), \(\mathrm{OR}=4.19\), \(q=.004\)) and ADD (\(\beta=0.86\), \(\mathrm{OR}=2.37\), \(q=.007\)).
These patterns suggest that participants tended to engage both optimizers when establishing a new image goal or adding content.

In the AI-completed condition, optimizer use was negatively associated with REMOVE (\(\beta=-1.16\), \(\mathrm{OR}=0.31\), \(q<.001\)) and REPLACE (\(\beta=-0.83\), \(\mathrm{OR}=0.43\), \(q=.029\)). This indicates that participants used the AI-completed optimizer less often for deletion and substitution requests.
In the AI-scaffolded condition, optimizer use was positively associated with MODIFY actions (\(\beta=0.90\), \(\mathrm{OR}=2.45\), \(q=.004\)) and negatively associated with CONTROL actions (\(\beta=-0.65\), \(\mathrm{OR}=0.52\), \(q=.024\)).

\noindent\textbf{Qualitative findings about optimizer use cases:}
Across both optimizer conditions, participants described using the optimizer when they had an initial idea but needed help elaborating it (AI-completed: $I = 15/18$, $Q = 13/22$; AI-scaffolded: $I = 14/15$, $Q = 18/22$). $P24_{C}$ explained that they would use it \textit{``when I have a rough idea, but I don't have a full plan of what the image is going to be.''} Participants also used the optimizer to surface details they had not considered, such as design or layout decisions. As $P54_{S}$ noted, the optimized prompt asked more specific questions about elements they had \textit{``missed out on.''}

Conversely, participants, especially those in the AI-completed condition, sometimes bypassed the optimizer when their intention was already clear, or the requested revision was straightforward  (AI-completed: $I = 6/18$; AI-scaffolded: $I = 2/15$). $P31_{C}$, for example, explained, \textit{``I don't use the optimizer when I want to remove something because there's nothing to optimize. It's just to remove the stuff.''} $P56_{S}$ similarly noted, \textit{``Since I knew what direction I mainly wanted, it only helped beautify the picture a little better.''}

\subsubsection{Prompting strategy sequences across conditions.}

\begin{figure*}[t]
  \centering
  \includegraphics[width=\textwidth]{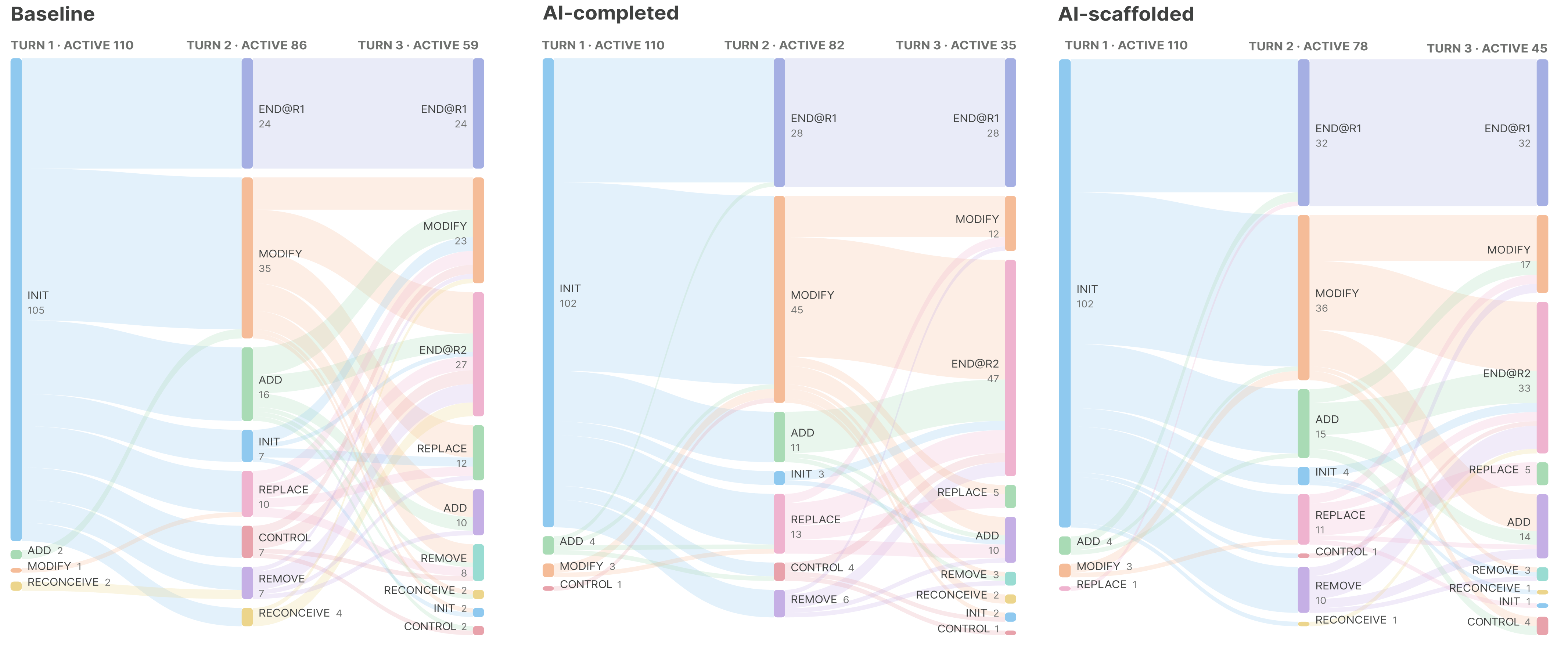}
  \caption{\textbf{Prompting strategy sequences across the first three interaction turns.}
  Sankey diagrams trace 110 image-creation sessions in each condition—Baseline, AI-completed, and AI-scaffolded—through the primary action coded at each turn. Flow widths and node labels indicate the number of sessions following each sequence, while \textsc{Active} reports the number of sessions that reached each turn. 
  \textsc{End@R1} and \textsc{End@R2} denote sessions in which the selected image was reached after the first or second turn, respectively.}
  \Description{Three Sankey diagrams show how prompting strategies change across the first three turns. Each diagram starts with 110 sessions, and wider bands represent more sessions following a transition. Most sessions begin with INIT, and MODIFY is the most frequent second-turn action in all three conditions. In Baseline, AI-completed, and AI-scaffolded order, 86, 82, and 78 sessions reach turn two, and 59, 35, and 45 reach turn three. End markers show sessions in which the selected image was reached after turn one or two. Table 4 lists the most frequent paths among sessions that reached turn three.}
  \label{fig:prompting-paths}
\end{figure*}

Across all three conditions, most creation sessions began with INIT (Baseline: 105/110; AI-completed: 102/110; AI-scaffolded: 102/110). As shown in Figure~\ref{fig:prompting-paths} and Table~\ref{tab:frequent-three-round-paths}, \textbf{the Baseline condition} had the most sessions reaching at least three rounds (59/110, 53.6\%) and 26 distinct three-round sequences. Its four most common sequences each accounted for 10.2--11.9\%, indicating a relatively dispersed sequence distribution.
\textbf{The AI-completed condition} had the lowest continuation to the third round (35/110, 31.8\%) and 17 distinct three-round sequences. INIT $\rightarrow$ MODIFY $\rightarrow$ MODIFY was the most common sequence (9/35, 25.7\%).
\textbf{The AI-scaffolded condition} had the most single-round sessions (32/110, 29.1\%; AI-completed: 28/110, 25.5\%; Baseline: 24/110, 21.8\%). However, more AI-scaffolded sessions reached the third round than AI-completed sessions (45/110, 40.9\% vs. 35/110, 31.8\%). Among these sessions, INIT $\rightarrow$ MODIFY $\rightarrow$ MODIFY was also the most common sequence (9/45, 20.0\%). INIT $\rightarrow$ MODIFY $\rightarrow$ ADD (7/45, 15.6\%) and INIT $\rightarrow$ REPLACE $\rightarrow$ REPLACE (5/45, 11.1\%) were descriptively more frequent than in the Baseline (10.2\% and 1.7\%, respectively) and AI-completed conditions (11.4\% and 8.6\%, respectively).

\aptLtoX{\begin{table*}[h]
  \centering
  \caption{Most frequent sequences through the first three interaction rounds by condition. Percentages are calculated among sessions that reached the third round.}
  \label{tab:frequent-three-round-paths}
  \scriptsize
  \setlength{\tabcolsep}{8pt}
  \renewcommand{\arraystretch}{1.16}
  \begin{tabular}{@{}p{.70\textwidth}cc@{}}
    \toprule
    \textbf{Three-round interaction sequence}
      & \textbf{Count}
      & \textbf{Percentage} \\
    \midrule

    \multicolumn{3}{@{}l}{
      \textit{\textbf{Baseline ($n=59$)}}
    } \\
    \texttt{INIT} $\rightarrow$ \texttt{MODIFY} $\rightarrow$ \texttt{REPLACE}
      & 7 & 11.9\% \\
    \texttt{INIT} $\rightarrow$ \texttt{MODIFY} $\rightarrow$ \texttt{ADD}
      & 6 & 10.2\% \\
    \texttt{INIT} $\rightarrow$ \texttt{ADD} $\rightarrow$ \texttt{MODIFY}
      & 6 & 10.2\% \\
    \texttt{INIT} $\rightarrow$ \texttt{MODIFY} $\rightarrow$ \texttt{MODIFY}
      & 6 & 10.2\% \\

    \midrule
    \multicolumn{3}{@{}l}{
      \textit{\textbf{AI-completed ($n=35$)}}
    } \\
    \texttt{INIT} $\rightarrow$ \texttt{MODIFY} $\rightarrow$ \texttt{MODIFY}
      & 9 & 25.7\% \\
    \texttt{INIT} $\rightarrow$ \texttt{MODIFY} $\rightarrow$ \texttt{ADD}
      & 4 & 11.4\% \\
    \texttt{INIT} $\rightarrow$ \texttt{REPLACE} $\rightarrow$ \texttt{ADD}
      & 3 & 8.6\% \\
    \texttt{INIT} $\rightarrow$ \texttt{REPLACE} $\rightarrow$ \texttt{REPLACE}
      & 3 & 8.6\% \\

    \midrule
    \multicolumn{3}{@{}l}{
      \textit{\textbf{AI-scaffolded ($n=45$)}}
    } \\
    \texttt{INIT} $\rightarrow$ \texttt{MODIFY} $\rightarrow$ \texttt{MODIFY}
      & 9 & 20.0\% \\
    \texttt{INIT} $\rightarrow$ \texttt{MODIFY} $\rightarrow$ \texttt{ADD}
      & 7 & 15.6\% \\
    \texttt{INIT} $\rightarrow$ \texttt{REPLACE} $\rightarrow$ \texttt{REPLACE}
      & 5 & 11.1\% \\
    \texttt{INIT} $\rightarrow$ \texttt{ADD} $\rightarrow$ \texttt{ADD}
      & 3 & 6.7\% \\
    \texttt{INIT} $\rightarrow$ \texttt{ADD} $\rightarrow$ \texttt{MODIFY}
      & 3 & 6.7\% \\

    \bottomrule
  \end{tabular}
\Description{A three-column table lists common prompting paths, their counts, and their percentages among sessions that reached round three. In Baseline, the leading path is INIT, MODIFY, then REPLACE, with 7 of 59 sessions (11.9 percent). In both AI conditions, the leading path is INIT followed by two MODIFY actions, with 9 of 35 sessions (25.7 percent) in AI-completed and 9 of 45 (20.0 percent) in AI-scaffolded. Two paths tie for fourth place in AI-scaffolded, so five paths are shown for that condition.}
  \begin{flushleft}
    \scriptsize\textit{Note.}
    Only sessions that reached the third interaction round are included.
    The AI-scaffolded condition contains five rows because two sequences tied for
    fourth place.
  \end{flushleft}
\end{table*}}{\begin{table*}[h]
  \centering
  \caption{Most frequent sequences through the first three interaction rounds by condition. Percentages are calculated among sessions that reached the third round.}
  \label{tab:frequent-three-round-paths}
  \scriptsize
  \setlength{\tabcolsep}{3pt}
  \renewcommand{\arraystretch}{1.16}
  \begin{tabular}{@{}p{\dimexpr.76\textwidth-4\tabcolsep\relax}cc@{}}
    \toprule
    \textbf{Three-round interaction sequence}
      & \makebox[.12\textwidth][c]{\textbf{Count}}
      & \makebox[.12\textwidth][c]{\textbf{Percentage}} \\
    \midrule

    \multicolumn{3}{@{}l}{
      \textit{\textbf{Baseline ($n=59$)}}
    } \\
    \texttt{INIT} $\rightarrow$ \texttt{MODIFY} $\rightarrow$ \texttt{REPLACE}
      & 7 & 11.9\% \\
    \texttt{INIT} $\rightarrow$ \texttt{MODIFY} $\rightarrow$ \texttt{ADD}
      & 6 & 10.2\% \\
    \texttt{INIT} $\rightarrow$ \texttt{ADD} $\rightarrow$ \texttt{MODIFY}
      & 6 & 10.2\% \\
    \texttt{INIT} $\rightarrow$ \texttt{MODIFY} $\rightarrow$ \texttt{MODIFY}
      & 6 & 10.2\% \\

    \midrule
    \multicolumn{3}{@{}l}{
      \textit{\textbf{AI-completed ($n=35$)}}
    } \\
    \texttt{INIT} $\rightarrow$ \texttt{MODIFY} $\rightarrow$ \texttt{MODIFY}
      & 9 & 25.7\% \\
    \texttt{INIT} $\rightarrow$ \texttt{MODIFY} $\rightarrow$ \texttt{ADD}
      & 4 & 11.4\% \\
    \texttt{INIT} $\rightarrow$ \texttt{REPLACE} $\rightarrow$ \texttt{ADD}
      & 3 & 8.6\% \\
    \texttt{INIT} $\rightarrow$ \texttt{REPLACE} $\rightarrow$ \texttt{REPLACE}
      & 3 & 8.6\% \\

    \midrule
    \multicolumn{3}{@{}l}{
      \textit{\textbf{AI-scaffolded ($n=45$)}}
    } \\
    \texttt{INIT} $\rightarrow$ \texttt{MODIFY} $\rightarrow$ \texttt{MODIFY}
      & 9 & 20.0\% \\
    \texttt{INIT} $\rightarrow$ \texttt{MODIFY} $\rightarrow$ \texttt{ADD}
      & 7 & 15.6\% \\
    \texttt{INIT} $\rightarrow$ \texttt{REPLACE} $\rightarrow$ \texttt{REPLACE}
      & 5 & 11.1\% \\
    \texttt{INIT} $\rightarrow$ \texttt{ADD} $\rightarrow$ \texttt{ADD}
      & 3 & 6.7\% \\
    \texttt{INIT} $\rightarrow$ \texttt{ADD} $\rightarrow$ \texttt{MODIFY}
      & 3 & 6.7\% \\

    \bottomrule
  \end{tabular}
\Description{A three-column table lists common prompting paths, their counts, and their percentages among sessions that reached round three. In Baseline, the leading path is INIT, MODIFY, then REPLACE, with 7 of 59 sessions (11.9 percent). In both AI conditions, the leading path is INIT followed by two MODIFY actions, with 9 of 35 sessions (25.7 percent) in AI-completed and 9 of 45 (20.0 percent) in AI-scaffolded. Two paths tie for fourth place in AI-scaffolded, so five paths are shown for that condition.}
  \begin{flushleft}
    \scriptsize\textit{Note.}
    Only sessions that reached the third interaction round are included.
    The AI-scaffolded condition contains five rows because two sequences tied for
    fourth place.
  \end{flushleft}
\end{table*}}

\subsection{RQ3: Creative Space of Co-creation Outcomes}\label{sec:creative-space}

\subsubsection{Creative originality differed across conditions}

The permutation-calibrated Kruskal--Wallis test indicated a significant overall difference in visual originality across conditions ($H(2) = 10.29$, $p = .049$, $\epsilon^2 = .13$). In the post hoc permutation-calibrated Dunn tests, the AI-scaffolded condition had a higher mean originality score ($M = 0.197$, $SD = 0.037$) than the Baseline condition ($M = 0.161$, $SD = 0.036$). This pairwise contrast was marginally significant after Bonferroni correction ($z = 3.09$, $p = .053$, $r = .38$). Neither of the other two pairwise comparisons reached statistical significance.

\subsubsection {The AI-scaffolded condition was associated with greater creative diversity of co-creation outcomes.}

In terms of within-condition \textit{creative diversity}, it increased descriptively from Baseline ($\textit{M}=0.205$) to the AI-completed condition ($\textit{M}=0.222$) and the AI-scaffolded condition ($\textit{M}=0.261$). A pairwise permutation test with Bonferroni correction showed greater visual diversity in the AI-scaffolded condition than in the Baseline condition ($\Delta M = 0.056$, $p = .028$). The AI-completed condition did not differ significantly from either the Baseline condition ($\Delta M=0.017$, $p=1.000$) or the AI-scaffolded condition ($\Delta M=0.039$, $p=.235$).

\noindent\textbf{Qualitative findings about support for creative exploration:}
AI-scaffolded participants described the clarifying questions and options as prompting them to consider design alternatives that they had not initially envisioned ($I = 15/15$, $Q = 16/22$). $P45_{S}$ noted that the suggestions raised possibilities they \textit{``never would have thought of previously.''} Similarly, $P46_{S}$ described the optimizer as providing \textit{``different ideas and different options to choose to see how the photo will eventually look.''} For instance, $P50_{S}$ recalled initially planning to place a bed in the middle of a room, but then considering placements on the left or right after seeing the options.

A minority of participants ($I = 3/15$, $Q = 1/22$) viewed the three preset options as potentially constraining their creative exploration. For example, $P49_{S}$ noted that receiving additional ideas could make them \textit{``feel more limited by the options that [the optimizer] gives me.''} Similarly, $P48_{S}$ observed that \textit{``there might be some design that I may like even more than the three options''} and noted that she \textit{``did not consider other choices that were not provided by the prompt optimizer.''}

%% file: SECTIONS/5-Discussion.tex
\section{Discussion}

Our study compared two forms of prompt refinement support with a Baseline condition in T2I co-creation.
Both forms of support reduced extended iteration.
AI-completed prompt refinement was associated with lower ownership. AI-scaffolded prompt refinement was associated with greater visual diversity and a tendency toward greater visual originality. Ownership in the AI-scaffolded condition did not differ significantly from ownership in the Baseline condition. Articulation effectiveness was independently associated with ownership.
In the following, we discuss these findings and derive design implications for human-centered prompt refinement.

\subsection{Different Processes of Idea Development in Human-GenAI Image Co-creation}

\subsubsection{AI-completed optimizer reduces workload but at the cost of reduced ownership.}\label{sec:ai-completed}

Participants in the AI-completed condition reported lower perceived workload than those in the Baseline condition and completed fewer sessions involving extended iteration. Qualitative accounts similarly indicated that automatically refined prompts helped participants specify design details earlier and reduced the need for repeated revisions. 
These findings suggest that direct prompt completion may help participants turn vague intentions into concrete creative goals and image descriptions and may facilitate earlier convergence \cite{Reprompt2023wang,Promptcharm2024wang}.
The prompting strategy analysis provides further context for this interpretation. Participants were more likely to use the optimizer when establishing new generation goals (INIT) or adding content (ADD), but less likely to use it for more specific operations, such as removing (REMOVE) or replacing (REPLACE) existing elements. 
Together, these findings suggest that automated prompt completion may be particularly useful when users are still specifying or elaborating an initial idea.

However, this smooth, low-effort process of converging on an idea came with a trade-off.
Participants in the AI-completed condition reported a lower sense of ownership than those in the Baseline condition.
Qualitative accounts in Section \ref{sec:AIcompleted-ownership} suggest that participants sometimes attributed design details to the optimizer rather than to their own creative decisions. Some also described being influenced by the automatically refined prompt even though they retained the ability to modify it. 
This aligns with prior research in AI-assisted writing that automated AI assistance, which completed the task for participants, can lower perceived ownership \cite{LongerPrompts2025joshi, AIGhostwriter2024draxler}.
Our research extends this line of work to prompt refinement, where the process of artifact generation remains unchanged. When AI is involved in idea development and intention articulation, delegating the elaboration of underspecified design details to AI could still have implications for perceived ownership.

Beyond ownership, prompting sequence analysis also showed that participants' three-round interactions in this condition were more focused on modifying existing image attributes than on exploring a wider range of revision paths. 
This descriptive pattern may reflect an anchoring effect, whereby the automatically elaborated prompt made one design direction particularly salient before image generation \cite{GenAIFixation2024wadinambiarachchi}. 
Seeing that possibility realized in high-quality T2I output may also have made them less willing to try other ideas.
Alternatively, participants may also just have been sufficiently satisfied with the initial output and therefore focused on local refinements. Further research is needed to distinguish early convergence from design fixation.

\subsubsection{The AI-scaffolded optimizer may shift cognitive effort during idea development and support exploration.}

The AI-scaffolded condition also showed fewer sessions involving extended iteration than the Baseline, but we did not observe a significant difference in perceived workload between these conditions. 
This may reflect a shift in where participants put their cognitive effort during co-creation.
In the original co-creation process, participants used the previous image as a reference to identify and correct issues in the next iteration. 
By contrast, the questions and choices offered by the AI-scaffolded optimizer may offer another way: they create space for participants to think through and imagine their ideas in more detail before generating an image \cite{ProductiveVsReflective2025xu, DesignWeaver2025tao}.
The questions and choices broke a complex task into manageable directions that let participants consider, as noted in our qualitative data, that the optimizer \textit{``asking more specific questions about the design/layout,''}($P54_{S}$) prompted them to consider details they had overlooked, such as the material of the balcony table and the type of bed.
This may also explain why the AI-scaffolded group had the most single-turn sessions. 
Through questions, participants clarified their creative intentions in the prompt \cite{PromptCrafter2023baek} and may also have built mutual understanding with the system \cite{AskBeforeAfter2026jung}.

The greater visual diversity of outcomes in the AI-scaffolded condition relative to the Baseline suggests that this form of prompt refinement may also support creative exploration.
One possible explanation is that clarifying questions encourage users to reflect on emerging ideas and consider design dimensions that they might otherwise overlook \cite{Jamplate2024xu, FrameCreativeWork2021macneil, MetacognitiveSupportAgents2025gmeiner}. This interpretation is supported by qualitative accounts in which participants described encountering previously unconsidered alternatives (see Section \ref{sec:creative-space}). 
The prompting sequence analysis also showed that, among sessions reaching a third round, certain paths involving ADD and REPLACE were descriptively more common in the AI-scaffolded condition. 
Even with AI involvement before image generation, the options offered by the optimizer may have encouraged participants to explore more possibilities.

Nevertheless, the benefits of scaffolded support should be interpreted with care. A minority of participants in the AI-scaffolded condition found the preset options constraining and worried that they might overlook alternatives not offered by the system. This tension suggests that scaffolding can both open up and bound the creative space by shaping which design dimensions and alternatives become salient.

\subsection{Ownership in Cross-modal Co-creation: The Role of Intention Articulation}

Our exploratory beta regression revealed two significant factors associated with ownership: the AI-completed condition (relative to the Baseline) and articulation effectiveness. Participants in the AI-completed condition reported lower ownership, whereas those reporting greater articulation effectiveness also reported stronger ownership, after accounting for the other predictors in the model.
None of our log-based measures were significantly correlated with ownership.

Articulation effectiveness as a significant predictor suggests that
participants who felt they communicated their ideas more effectively to GenAI reported a stronger sense of ownership.
In prompt-centric T2I co-creation, users have limited opportunities to manipulate the artifact directly.
Therefore, when AI handles the entire process of producing the artifact, communicating a creative idea as clearly and fully as possible is an important way for users to contribute to and steer the creative outcome.
From a communication perspective, when users feel that the AI understands the intentions expressed in their prompts, they may feel that they have established common ground with the system \cite{GroundingCommunication}. This, in turn, may make users more likely to recognize the outcome as reflecting their own creative contribution \cite{AskBeforeAfter2026jung, MisCommunicating2025cros}.

However, we found no evidence of differences in articulation effectiveness across the three groups.
One possible explanation is that revising prompts with an optimizer is one of several ways users can communicate their ideas more effectively. Participants in the Baseline condition could refine their images over multiple turns by using earlier images as references. 
As $P16_{B}$ mentioned, \textit{``The tool itself helped express my idea by allowing me to reference images''}.
Thus, feedback from the generated images can itself serve as an effective scaffold \cite{AIorMe2024mahdavi, Promptify2023brade}.

Taken together, the AI-completed condition (relative to the Baseline) and articulation effectiveness were independently associated with ownership, suggesting a distinction between users’ perceived effectiveness in communicating their creative intentions and how they participate in articulating those intentions. 
As reflected in our qualitative findings, participants in the AI-completed condition felt influenced by AI-generated details even when they could revise the optimized prompts. In contrast, participants in the AI-scaffolded condition described selecting from AI-generated options and supplementing them with their own design details. 
These accounts illustrate different forms of participation in intention articulation that may not be captured by perceived articulation effectiveness alone.
Users may therefore feel that GenAI understands their expressed intentions and generates images that reflect what they envision, while feeling less involved in specifying and elaborating those intentions, which may contribute to a lower sense of ownership.

\subsection{Design Implications}

Together, our findings suggest that prompt refinement should be designed not only to make prompts more complete or efficient, but also to shape how users participate in articulating and developing their creative intentions in image co-creation. We outline three implications for designing more human-centered prompt-refinement systems. These implications extend beyond the particular interfaces evaluated in our study and warrant future empirical validation.

\subsubsection{Scaffold Intention Elaboration while Preserving Creative Exploration.}
Our results suggest that the questions and choices provided by the AI-scaffolded optimizer may offer an alternative way for participants to consider their designs in more detail before the image is generated.
Questions break down a complex task into smaller goals that participants can easily understand and think about \cite{FrameCreativeWork2021macneil, Dbox2025ma}, while the provided choices help participants see different possibilities. However, some participants also perceived the preset options as constraining their exploration.
Therefore, future prompt-refinement designs could first surface underspecified design dimensions through open-ended questions \cite{PromptCrafter2023baek}, allowing users to elaborate on their ideas before requesting possible options. When users need further guidance, particularly for dimensions requiring specialized knowledge, systems could provide contrasting alternatives or examples in the target modality \cite{AdaptivePromptElicitation2026wen}. Systems could also allow users to request additional alternatives \cite{DesignWeaver2025tao} or leave certain dimensions unresolved. 

\subsubsection{Support Articulation Agency and Establish Mutual Understanding in Cross-modal Co-creation}
In our study, articulation effectiveness emerged as a significant factor associated with ownership when co-creating images with GenAI.
This suggests a future design implication to better support the articulation of creative intentions.
For example, systems could support users in explicitly expressing high-level creative intentions, such as emotions, atmosphere, narrative goals, and the meanings they want to convey \cite{Reprompt2023wang, IntentFlow2025kim}. Furthermore, systems could provide a layered articulation support mechanism to gradually guide users from abstract to concrete expressions \cite{Sensecape2023suh}.
Meanwhile, future systems could provide more explicit feedback mechanisms \cite{MisCommunicating2025cros, NoExplainability2020smith} to help users assess whether the system has accurately understood their creative intentions and to build mutual understanding.

\subsubsection{Align Prompt Refinement Support With Users' Intention States and Revision Goals.}
Our results indicated that different prompting strategies were associated with different preferences for using prompt refinement.
This suggests that prompt refinement support should not remain static throughout the entire design task.
As design is a complex, multi-stage process \cite{CreativeProcess,InteractionDesignGenAI2024muehlhaus}, future systems could consider providing dynamic support at different stages.
For example, in the early stages of creation, systems could use questions and multiple possible options to help users explore ideas \cite{ExploringChallenges2023gmeiner, BeyondAutomation2025khan}. 
During revision, systems could help users localize unsatisfactory regions before iterating \cite{Promptcharm2024wang, InteractionDesignGenAI2024muehlhaus}.
In the evaluation stage, they could offer different perspectives \cite{Criticmate2026ko}. Systems could also support users in moving back and forth between different stages \cite{CreativeProcess}.
Furthermore, given the potential trade-offs between reducing articulation burden and sustaining participation, systems could allow users to choose between different forms of assistance in intention articulation. Such flexible support could better accommodate users' evolving creative goals and desired involvement throughout co-creation.

%% file: SECTIONS/6-Limitation-and-Future-Work.tex
\section{Limitations and Future Work}

Our study has several limitations. First, we compared two end-to-end forms of prompt refinement support. The T2I model, task, core interface, and diagnosis phase were comparable, while the AI-completed and AI-scaffolded optimizers differed in direct rewriting, clarifying questions, and preset options. The observed ownership and creative-outcome patterns therefore reflect condition-level differences. Factorial or ablation studies could isolate these features and test how the division of articulation work influences ownership. To follow up on the exploratory association between perceived articulation effectiveness and ownership, future studies could vary images' fidelity to participants' stated design requirements while holding their prompt-writing role constant. A manipulation check could test whether this changes perceived articulation effectiveness.

Second, our embedding-based measures of final images' visual distinctiveness and heterogeneity \cite{Homogenization2024anderson, AIimageGenerators2025han} limit creative-outcome claims to visual originality and diversity. Because T2I generation seeds were unfixed in all conditions, identical prompts could yield different images, adding variability to the visual outcome measures and potentially affecting how many interaction rounds participants completed. Our three-item ownership self-report scale ($\alpha = .791$) focused on authorship and contribution and may miss other facets of psychological ownership or be sensitive to demand characteristics and satisfaction with the final images. Future work could supplement embedding-based measures with participant and expert assessments, fix or log seeds and replay prompts across multiple seeds, and pair multidimensional ownership instruments \cite{PsychologicalOwnership2009avey} with behavioral or attributional measures, such as how participants divide credit between themselves and the AI. SHAP \cite{SHAP} could assess feature contributions to ownership predictions.

Third, we studied intention-articulation work in text-based T2I prompt refinement, where text remains central \cite{ReviewGenAIImageTool2026park}. Sketching, region-based editing, layout manipulation, and voice may change how users articulate intentions and perceive their contributions \cite{Interaction-AugmentedInstruction2026shen}. Future studies could compare AI-completed and AI-scaffolded support across text-only, visual, and mixed-modal workflows.

Finally, we recruited local community members with prior LLM experience and no formal design training for a controlled comparison. They designed five views of an ideal cabin in a single, time-limited task. Ownership and the value of articulation support may vary across users and tasks.
Future studies could test both forms of support across more diverse users, tasks, and domains and examine moderation by expertise, language background, and prior AI experience.

%% file: SECTIONS/7-Conclusion.tex
\section{Conclusion}
This work examined how prompt refinement support shapes users' participation and outcomes in human--GenAI image co-creation. Through a between-subjects study with 66 participants, we compared an AI-completed optimizer, an AI-scaffolded optimizer, and a baseline condition. 
Both optimizers reduced extended iteration, but they produced different trade-offs. AI-completed optimization reduced perceived workload while being associated with lower ownership.
In contrast, AI-scaffolded optimization was associated with more visually diverse co-created designs and did not significantly reduce ownership relative to the baseline.
Meanwhile, articulation effectiveness was independently associated with ownership.
Future prompt-refinement systems should therefore support co-articulation by helping users identify and explore underspecified aspects of an idea while retaining their responsibility for design decisions.

%% file: SECTIONS/References.bib
@article{GEE2001mancl,
  title={A covariance estimator for GEE with improved small-sample properties},
  author={Mancl, Lloyd A and DeRouen, Timothy A},
  journal={Biometrics},
  volume={57},
  number={1},
  pages={126--134},
  year={2001},
  publisher={Wiley Online Library}
}

@article{PsychologicalOwnership2009avey,
  title={Psychological ownership: Theoretical extensions, measurement and relation to work outcomes},
  author={Avey, James B and Avolio, Bruce J and Crossley, Craig D and Luthans, Fred},
  journal={Journal of Organizational Behavior: The International Journal of Industrial, Occupational and Organizational Psychology and Behavior},
  volume={30},
  number={2},
  pages={173--191},
  year={2009},
  publisher={Wiley Online Library}
}

@article{SHAP,
  title={A unified approach to interpreting model predictions},
  author={Lundberg, Scott},
  journal={arXiv preprint arXiv:1705.07874},
  year={2017}
}

@inproceedings{HumanCreativity2025kumar,
  title={Human creativity in the age of llms: Randomized experiments on divergent and convergent thinking},
  author={Kumar, Harsh and Vincentius, Jonathan and Jordan, Ewan and Anderson, Ashton},
  booktitle={Proceedings of the 2025 CHI conference on human factors in computing systems},
  pages={1--18},
  year={2025}
}

@inproceedings{MetacognitiveSupportAgents2025gmeiner,
  title={Exploring the potential of metacognitive support agents for human-AI co-creation},
  author={Gmeiner, Frederic and Luo, Kaitao and Wang, Ye and Holstein, Kenneth and Martelaro, Nikolas},
  booktitle={Proceedings of the 2025 ACM Designing Interactive Systems Conference},
  pages={1244--1269},
  year={2025}
}

@inproceedings{7-roundInteraction2023zhu,
  title={Collaborative generative ai: Integrating gpt-k for efficient editing in text-to-image generation},
  author={Zhu, Wanrong and Wang, Xinyi and Lu, Yujie and Fu, Tsu-Jui and Wang, Xin and Eckstein, Miguel and Wang, William},
  booktitle={Proceedings of the 2023 Conference on Empirical Methods in Natural Language Processing},
  pages={11113--11122},
  year={2023}
}

@inproceedings{Adaptivesliders2025jain,
  title={Adaptivesliders: User-aligned semantic slider-based editing of text-to-image model output},
  author={Jain, Rahul and Goel, Amit and Niinuma, Koichiro and Gupta, Aakar},
  booktitle={Proceedings of the 2025 CHI Conference on Human Factors in Computing Systems},
  pages={1--27},
  year={2025}
}

@inproceedings{Criticmate2026ko,
  title={Criticmate: Stagewise Human--AI Co-Critique in Single-Screen UI Evaluation},
  author={Ko, Jisu and Choi, Jinyoung and Morales, Cielo and Kim, Dajung and Ko, Minsam},
  booktitle={Proceedings of the 2026 CHI Conference on Human Factors in Computing Systems},
  pages={1--22},
  year={2026}
}

@inproceedings{NoExplainability2020smith,
  title={No explainability without accountability: An empirical study of explanations and feedback in interactive ml},
  author={Smith-Renner, Alison and Fan, Ron and Birchfield, Melissa and Wu, Tongshuang and Boyd-Graber, Jordan and Weld, Daniel S and Findlater, Leah},
  booktitle={Proceedings of the 2020 chi conference on human factors in computing systems},
  pages={1--13},
  year={2020}
}

@inproceedings{AdaptivePromptElicitation2026wen,
  title={Adaptive Prompt Elicitation for Text-to-Image Generation},
  author={Wen, Xinyi and Hegemann, Lena and Jin, Xiaofu and Ma, Shuai and Oulasvirta, Antti},
  booktitle={Proceedings of the 31st International Conference on Intelligent User Interfaces},
  pages={730--754},
  year={2026}
}

@inproceedings{MisCommunicating2025cros,
  title={(Mis) Communicating with our AI Systems},
  author={Cros Vila, Laura and Sturm, Bob},
  booktitle={Proceedings of the 2025 CHI conference on human factors in computing systems},
  pages={1--9},
  year={2025}
}

@inproceedings{AskBeforeAfter2026jung,
  title={Ask Before or After? Clarification Timing and User Experience in Generative AI},
  author={Jung, Gyuyeon and Ho, Hua Yun and Quartson, Pamela and Cheshire, Coye},
  booktitle={Proceedings of the 2026 Conference on Creativity and Cognition},
  pages={1503--1509},
  year={2026}
}

@article{CreativeProcess,
  title={Modeling the creative process: A grounded theory analysis of creativity in the domain of art making},
  author={Mace, Mary-Anne and Ward, Tony},
  journal={Creativity research journal},
  volume={14},
  number={2},
  pages={179--192},
  year={2002},
  publisher={Taylor \& Francis}
}

@inproceedings{Sensecape2023suh,
  title={Sensecape: Enabling multilevel exploration and sensemaking with large language models},
  author={Suh, Sangho and Min, Bryan and Palani, Srishti and Xia, Haijun},
  booktitle={Proceedings of the 36th annual ACM symposium on user interface software and technology},
  pages={1--18},
  year={2023}
}

@misc{Prompt_optimizerGithub,
  author       = {Shen, Lin},
  title        = {Prompt Optimizer},
  howpublished = {\url{https://github.com/linshenkx/prompt-optimizer}},
  note         = {GitHub repository},
  year         = {2025}
}

@inproceedings{Jamplate2024xu,
  title={Jamplate: Exploring LLM-enhanced templates for idea reflection},
  author={Xu, Xiaotong and Yin, Jiayu and Gu, Catherine and Mar, Jenny and Zhang, Sydney and E, Jane L and Dow, Steven P},
  booktitle={Proceedings of the 29th International Conference on Intelligent User Interfaces},
  pages={907--921},
  year={2024}
}

@inproceedings{ExploringChallenges2023gmeiner,
  title={Exploring challenges and opportunities to support designers in learning to co-create with AI-based manufacturing design tools},
  author={Gmeiner, Frederic and Yang, Humphrey and Yao, Lining and Holstein, Kenneth and Martelaro, Nikolas},
  booktitle={Proceedings of the 2023 CHI conference on human factors in computing systems},
  pages={1--20},
  year={2023}
}

@inproceedings{BeyondAutomation2025khan,
  title={Beyond automation: how designers perceive AI as a creative partner in the divergent thinking stages of UI/UX Design},
  author={Khan, Abidullah and Shokrizadeh, Atefeh and Cheng, Jinghui},
  booktitle={Proceedings of the 2025 CHI conference on human factors in computing systems},
  pages={1--12},
  year={2025}
}

@article{BestQuery2025kim,
  title={“Journey of finding the best query”: Understanding the user experience of AI image generation system},
  author={Kim, Soomin and Eun, Jinsu and Oh, Changhoon and Lee, Joonhwan},
  journal={International Journal of Human--Computer Interaction},
  volume={41},
  number={2},
  pages={951--969},
  year={2025},
  publisher={Taylor \& Francis}
}

@inproceedings{LongerPrompts2025joshi,
  title={Writing with AI lowers psychological ownership, but longer prompts can help},
  author={Joshi, Nikhita and Vogel, Daniel},
  booktitle={Proceedings of the 7th ACM Conference on Conversational User Interfaces},
  pages={1--17},
  year={2025}
}

@article{AIGC-SupportedDesignIdeation2025fu,
  title={Evaluating the impact of AIGC-Supported design ideation on Designers’ cognitive load and creativity},
  author={Fu, Jinchi and Zhong, Wanming and Shen, Muyao and Chen, Dengkai},
  journal={Displays},
  pages={103275},
  year={2025},
  publisher={Elsevier}
}

@inproceedings{GenAIFixation2024wadinambiarachchi,
  title={The effects of generative AI on design fixation and divergent thinking},
  author={Wadinambiarachchi, Samangi and Kelly, Ryan M and Pareek, Saumya and Zhou, Qiushi and Velloso, Eduardo},
  booktitle={Proceedings of the 2024 CHI conference on human factors in computing systems},
  pages={1--18},
  year={2024}
}

@inproceedings{ControlIsTrajectory2026issak,
  title={“Control Is a Trajectory, Not a Point”: Conceptualizing Control in Human-AI Co-Creativity},
  author={Issak, Alayt and Rezwana, Jeba and Harteveld, Casper},
  booktitle={Proceedings of the 2026 CHI Conference on Human Factors in Computing Systems},
  pages={1--17},
  year={2026}
}

@inproceedings{Dbox2025ma,
  title={Dbox: Scaffolding algorithmic programming learning through learner-llm co-decomposition},
  author={Ma, Shuai and Wang, Junling and Zhang, Yuanhao and Ma, Xiaojuan and Wang, April Yi},
  booktitle={Proceedings of the 2025 CHI Conference on Human Factors in Computing Systems},
  pages={1--20},
  year={2025}
}

@inproceedings{Ai-instruments2025riche,
  title={Ai-instruments: Embodying prompts as instruments to abstract \& reflect graphical interface commands as general-purpose tools},
  author={Riche, Nathalie and Offenwanger, Anna and Gmeiner, Frederic and Brown, David and Romat, Hugo and Pahud, Michel and Marquardt, Nicolai and Inkpen, Kori and Hinckley, Ken},
  booktitle={Proceedings of the 2025 CHI Conference on Human Factors in Computing Systems},
  pages={1--18},
  year={2025}
}

@inproceedings{IntentTagging2025gmeiner,
  title={Intent tagging: Exploring micro-prompting interactions for supporting granular human-GenAI co-creation workflows},
  author={Gmeiner, Frederic and Marquardt, Nicolai and Bentley, Michael and Romat, Hugo and Pahud, Michel and Brown, David and Roseway, Asta and Martelaro, Nikolas and Holstein, Kenneth and Hinckley, Ken and others},
  booktitle={Proceedings of the 2025 CHI Conference on Human Factors in Computing Systems},
  pages={1--31},
  year={2025}
}

@inproceedings{FrameCreativeWork2021macneil,
  title={Framing creative work: Helping novices frame better problems through interactive scaffolding},
  author={MacNeil, Stephen and Ding, Zijian and Quan, Kexin and Parashos, Thomas j and Sun, Yajie and Dow, Steven P},
  booktitle={Proceedings of the 13th Conference on Creativity and Cognition},
  pages={1--10},
  year={2021}
}

@article{GroundingCommunication,
  title={Grounding in communication},
  author={Clark, Herbert H and Brennan, Susan E},
  year={1991},
  publisher={American Psychological Association}
}

@article{HowPromptingEditingOwnership2026pennanen,
  title={How prompting and editing shape psychological ownership in AI-assisted creative writing},
  author={Pennanen, Niki and Kanerva, Pyry and Guckelsberger, Christian},
  journal={Computers in Human Behavior: Artificial Humans},
  pages={100381},
  year={2026},
  publisher={Elsevier}
}

@inproceedings{FromPlanningToRevision2026gero,
  title={From Planning to Revision: How AI Writing Support at Different Stages Alters Ownership},
  author={Gero, Katy Ilonka and Long, Tao and Schnitzler, Carly and Dhillon, Paramveer},
  booktitle={Proceedings of the 2026 Designing Interactive Systems Conference},
  pages={2903--2934},
  year={2026}
}

@inproceedings{HerdingAICats2023zamfirescu,
  title={Herding AI cats: Lessons from designing a chatbot by prompting GPT-3},
  author={Zamfirescu-Pereira, JD and Wei, Heather and Xiao, Amy and Gu, Kitty and Jung, Grace and Lee, Matthew G and Hartmann, Bjoern and Yang, Qian},
  booktitle={Proceedings of the 2023 ACM Designing Interactive Systems Conference},
  pages={2206--2220},
  year={2023}
}

@inproceedings{ParadigmCreativeOwnership2026polimetla,
  title={A Paradigm for Creative Ownership},
  author={Polimetla, Tejaswi and Gero, Katy Ilonka and Glassman, Elena L},
  booktitle={Proceedings of the 2026 CHI Conference on Human Factors in Computing Systems},
  pages={1--16},
  year={2026}
}

@article{thematicTheory,
  title={Using thematic analysis in psychology},
  author={Braun, Virginia and Clarke, Victoria},
  journal={Qualitative research in psychology},
  volume={3},
  number={2},
  pages={77--101},
  year={2006},
  publisher={Taylor \& Francis}
}

@article{7-roundIteration2025trinh,
  title={A picture is worth a thousand prompts? efficacy of iterative human-driven prompt refinement in image regeneration tasks},
  author={Trinh, Khoi and Seidenberger, Scott and Wijewickrama, Raveen and Jadliwala, Murtuza and Maiti, Anindya},
  journal={arXiv preprint arXiv:2504.20340},
  year={2025}
}

@article{PromptPilot2025kim,
  title={PromptPilot: Exploring user experience of prompting with AI-enhanced initiative in LLMs},
  author={Kim, Soomin and Eun, Jinsu and Park, Yoobin Elyson and Lee, Kwangwon and Lee, Gyuho and Lee, Joonhwan},
  journal={International Journal of Human--Computer Interaction},
  volume={41},
  number={23},
  pages={14779--14801},
  year={2025},
  publisher={Taylor \& Francis}
}

@inproceedings{Homogenization2024anderson,
  title={Homogenization effects of large language models on human creative ideation},
  author={Anderson, Barrett R and Shah, Jash Hemant and Kreminski, Max},
  booktitle={Proceedings of the 16th conference on creativity \& cognition},
  pages={413--425},
  year={2024}
}

@inproceedings{AIimageGenerators2025han,
  title={Understanding user perceptions and the role of AI image generators in image creation workflows},
  author={Han, Shu-Jung and Fussell, Susan R},
  booktitle={Proceedings of the 2025 CHI Conference on Human Factors in Computing Systems},
  pages={1--17},
  year={2025}
}

@inproceedings{AIforCreativity2026li,
  title={AI for Creativity: A GenAI-Based Approach for Early Concept Design and Its Impact on Senior Architects},
  author={Li, Jiajuan and Wang, Xia and Liu, Chengzhong and Chen, Yaxin and Fang, Le and Xu, Yingqing and Zhang, Lie and Lee, Kun-Pyo and Wang, Stephen Jia},
  booktitle={Proceedings of the 2026 CHI Conference on Human Factors in Computing Systems},
  pages={1--22},
  year={2026}
}

@article{AICMusicOwnership2026,
  title={Subjective task load and psychological ownership in generative AI collaborative music creation: mechanisms shaping creators’ state sense of agency},
  author={He, Wenting},
  journal={Frontiers in Psychology},
  volume={17},
  pages={1835406},
  year={2026},
  publisher={Frontiers Media SA}
}

@inproceedings{ReviewGenAIImageTool2026park,
  title={Interaction Methods in Generative AI Image Tools: A Review of Trends and Design Opportunities Across HCI and Industry},
  author={Park, Hyerim and Eiband, Malin and Luckow, Andre and Sedlmair, Michael},
  booktitle={Proceedings of the 2026 CHI Conference on Human Factors in Computing Systems},
  pages={1--27},
  year={2026}
}

@article{SecondMind2024wan,
  title={" It Felt Like Having a Second Mind": Investigating Human-AI Co-creativity in Prewriting with Large Language Models},
  author={Wan, Qian and Hu, Siying and Zhang, Yu and Wang, Piaohong and Wen, Bo and Lu, Zhicong},
  journal={Proceedings of the ACM on human-computer interaction},
  volume={8},
  number={CSCW1},
  pages={1--26},
  year={2024},
  publisher={ACM New York, NY, USA}
}

@inproceedings{Promptify2023brade,
  title={Promptify: Text-to-image generation through interactive prompt exploration with large language models},
  author={Brade, Stephen and Wang, Bryan and Sousa, Mauricio and Oore, Sageev and Grossman, Tovi},
  booktitle={Proceedings of the 36th Annual ACM Symposium on User Interface Software and Technology},
  pages={1--14},
  year={2023}
}

@article{PromptCrafter2023baek,
  title={PromptCrafter: Crafting text-to-image prompt through mixed-initiative dialogue with LLM},
  author={Baek, Seungho and Im, Hyerin and Ryu, Jiseung and Park, Juhyeong and Lee, Takyeon},
  journal={arXiv preprint arXiv:2307.08985},
  year={2023}
}

@inproceedings{DesignWeaver2025tao,
  title={DesignWeaver: dimensional scaffolding for text-to-image product design},
  author={Tao, Sirui and Liang, Ivan and Peng, Cindy and Wang, Zhiqing and Palani, Srishti and Dow, Steven P},
  booktitle={Proceedings of the 2025 CHI Conference on Human Factors in Computing Systems},
  pages={1--26},
  year={2025}
}

@inproceedings{Creativeconnect2024choi,
  title={Creativeconnect: Supporting reference recombination for graphic design ideation with generative ai},
  author={Choi, DaEun and Hong, Sumin and Park, Jeongeon and Chung, John Joon Young and Kim, Juho},
  booktitle={Proceedings of the 2024 CHI Conference on Human Factors in Computing Systems},
  pages={1--25},
  year={2024}
}

@inproceedings{Reprompt2023wang,
  title={Reprompt: Automatic prompt editing to refine ai-generative art towards precise expressions},
  author={Wang, Yunlong and Shen, Shuyuan and Lim, Brian Y},
  booktitle={Proceedings of the 2023 CHI conference on human factors in computing systems},
  pages={1--29},
  year={2023}
}

@inproceedings{PromptingDiscovery2024almeda,
  title={Prompting for discovery: Flexible sense-making for ai art-making with dreamsheets},
  author={Almeda, Shm Garanganao and Zamfirescu-Pereira, JD and Kim, Kyu Won and Mani Rathnam, Pradeep and Hartmann, Bjoern},
  booktitle={Proceedings of the 2024 CHI conference on human factors in computing systems},
  pages={1--17},
  year={2024}
}

@inproceedings{Promptcharm2024wang,
  title={Promptcharm: Text-to-image generation through multi-modal prompting and refinement},
  author={Wang, Zhijie and Huang, Yuheng and Song, Da and Ma, Lei and Zhang, Tianyi},
  booktitle={Proceedings of the 2024 CHI conference on human factors in computing systems},
  pages={1--21},
  year={2024}
}

@inproceedings{Expandora2025choi,
  title={Expandora: Broadening Design Exploration with Text-to-Image Model},
  author={Choi, DaEun and Son, Kihoon and Jung, HyunJoon and Kim, Juho},
  booktitle={Proceedings of the Extended Abstracts of the CHI Conference on Human Factors in Computing Systems},
  pages={1--10},
  year={2025}
}

@incollection{InterpersonalCommunicationSatisfaction2010rubin,
  title={Interpersonal communication satisfaction inventory},
  author={Rubin, Rebecca B and Palmgreen, Philip and Sypher, Howard E},
  booktitle={Communication Research Measures},
  pages={217--222},
  year={2020},
  publisher={Routledge}
}

@article{FeelingHeard2023roos,
  title={Feeling heard: Operationalizing a key concept for social relations},
  author={Roos, Carla Anne and Postmes, Tom and Koudenburg, Namkje},
  journal={Plos one},
  volume={18},
  number={11},
  pages={e0292865},
  year={2023},
  publisher={Public Library of Science San Francisco, CA USA}
}

@article{InterpersonalCommunicationInventory1971bienvenu,
  title={An interpersonal communication inventory},
  author={Bienvenu Sr, Millard J},
  journal={Journal of communication},
  volume={21},
  number={4},
  pages={381--388},
  year={1971},
  publisher={Oxford University Press}
}

@inproceedings{ProductiveVsReflective2025xu,
  title={Productive vs. reflective: how different ways of integrating AI into design workflows affect cognition and motivation},
  author={Xu, Xiaotong and Konnova, Arina and Gao, Bianca and Peng, Cindy and Vo, Dave and Dow, Steven P},
  booktitle={Proceedings of the 2025 CHI Conference on Human Factors in Computing Systems},
  pages={1--15},
  year={2025}
}

@article{ExplorationvsFixation2025wen,
  title={Exploration vs. Fixation: Scaffolding Divergent and Convergent Thinking for Human-AI Co-Creation with Generative Models},
  author={Wen, Chao and Phung, Tung and Mehrotra, Pronita and Gulwani, Sumit and Beaty, Roger E and Nagashima, Tomohiro and Singla, Adish},
  journal={arXiv preprint arXiv:2512.18388},
  year={2025}
}

@inproceedings{TimingMatters2025qin,
  title={Timing Matters: How Using LLMs at Different Timings Influences Writers' Perceptions and Ideation Outcomes in AI-Assisted Ideation},
  author={Qin, Peinuan and Yang, Chi-Lan and Li, Jingshu and Wen, Jing and Lee, Yi-Chieh},
  booktitle={Proceedings of the 2025 CHI Conference on Human Factors in Computing Systems},
  pages={1--16},
  year={2025}
}

@article{AIGhostwriter2024draxler,
  title={The AI ghostwriter effect: When users do not perceive ownership of AI-generated text but self-declare as authors},
  author={Draxler, Fiona and Werner, Anna and Lehmann, Florian and Hoppe, Matthias and Schmidt, Albrecht and Buschek, Daniel and Welsch, Robin},
  journal={ACM Transactions on Computer-Human Interaction},
  volume={31},
  number={2},
  pages={1--40},
  year={2024},
  publisher={ACM New York, NY}
}

@incollection{NASA-TLX,
  title={Development of NASA-TLX (Task Load Index): Results of empirical and theoretical research},
  author={Hart, Sandra G and Staveland, Lowell E},
  booktitle={Advances in psychology},
  volume={52},
  pages={139--183},
  year={1988},
  publisher={Elsevier}
}

@inproceedings{DesigningwithAI2023chiou,
  title={Designing with AI: An exploration of co-ideation with image generators},
  author={Chiou, Li-Yuan and Hung, Peng-Kai and Liang, Rung-Huei and Wang, Chun-Teng},
  booktitle={Proceedings of the 2023 ACM designing interactive systems conference},
  pages={1941--1954},
  year={2023}
}

@inproceedings{DesignGuidelines2022,
  title={Design guidelines for prompt engineering text-to-image generative models},
  author={Liu, Vivian and Chilton, Lydia B},
  booktitle={Proceedings of the 2022 CHI conference on human factors in computing systems},
  pages={1--23},
  year={2022}
}

@article{TaxonomyT2I2024Oppenlaender,
  title={A taxonomy of prompt modifiers for text-to-image generation},
  author={Oppenlaender, Jonas},
  journal={Behaviour \& Information Technology},
  volume={43},
  number={15},
  pages={3763--3776},
  year={2024},
  publisher={Taylor \& Francis}
}

@inproceedings{AIdeation2025wang,
  title={AIdeation: Designing a human-AI collaborative ideation system for concept designers},
  author={Wang, Wen-Fan and Lu, Chien-Ting and Ponsa i Campany{\`a}, Nil and Chen, Bing-Yu and Chen, Mike Y},
  booktitle={Proceedings of the 2025 chi conference on human factors in computing systems},
  pages={1--28},
  year={2025}
}

@article{COFI2023rezwana,
  title={Designing creative AI partners with COFI: A framework for modeling interaction in human-AI co-creative systems},
  author={Rezwana, Jeba and Maher, Mary Lou},
  journal={ACM Transactions on Computer-Human Interaction},
  volume={30},
  number={5},
  pages={1--28},
  year={2023},
  publisher={ACM New York, NY}
}

@inproceedings{TeamEmbrace2024han,
  title={When teams embrace AI: human collaboration strategies in generative prompting in a creative design task},
  author={Han, Yuanning and Qiu, Ziyi and Cheng, Jiale and Lc, Ray},
  booktitle={Proceedings of the 2024 CHI Conference on Human Factors in Computing Systems},
  pages={1--14},
  year={2024}
}

@inproceedings{DesignPrinciple2024weisz,
  title={Design principles for generative AI applications},
  author={Weisz, Justin D and He, Jessica and Muller, Michael and Hoefer, Gabriela and Miles, Rachel and Geyer, Werner},
  booktitle={Proceedings of the 2024 CHI Conference on Human Factors in Computing Systems},
  pages={1--22},
  year={2024}
}

@inproceedings{MetacognitiveDemand2024tankelevitch,
  title={The metacognitive demands and opportunities of generative AI},
  author={Tankelevitch, Lev and Kewenig, Viktor and Simkute, Auste and Scott, Ava Elizabeth and Sarkar, Advait and Sellen, Abigail and Rintel, Sean},
  booktitle={Proceedings of the 2024 CHI Conference on Human Factors in Computing Systems},
  pages={1--24},
  year={2024}
}

@inproceedings{ChoiceoverControl2023dang,
  title={Choice over control: How users write with large language models using diegetic and non-diegetic prompting},
  author={Dang, Hai and Goller, Sven and Lehmann, Florian and Buschek, Daniel},
  booktitle={Proceedings of the 2023 CHI Conference on Human Factors in Computing Systems},
  pages={1--17},
  year={2023}
}

@article{ConceptualDesign,
  title={Conceptual design},
  author={Andreasen, M Myrup and Hansen, Claus Thorp and Cash, Philip},
  journal={Cham, Switzerland: Springer},
  year={2015},
  publisher={Springer}
}

@inproceedings{AIorMe2024mahdavi,
  title={Is it AI or is it me? Understanding users’ prompt journey with text-to-image generative AI tools},
  author={Mahdavi Goloujeh, Atefeh and Sullivan, Anne and Magerko, Brian},
  booktitle={Proceedings of the 2024 CHI Conference on Human Factors in Computing Systems},
  pages={1--13},
  year={2024}
}

@article{InteractionDesignGenAI2024muehlhaus,
  title={Interaction design with generative AI: An empirical study of emerging strategies across the four phases of design},
  author={Muehlhaus, Marie and Steimle, J{\"u}rgen},
  journal={arXiv preprint arXiv:2411.02662},
  year={2024}
}

@inproceedings{PartneringGenerativeAI2026maier,
  title={Partnering with Generative AI: Experimental Evaluation of Model-Led and Human-Led Interaction in Human-AI Co-Creation},
  author={Maier, Sebastian and Schneider, Manuel and Feuerriegel, Stefan},
  booktitle={Proceedings of the 2026 CHI Conference on Human Factors in Computing Systems},
  pages={1--28},
  year={2026}
}

@article{ExploringCollaborationPatterns2025zhang,
  title={Exploring collaboration patterns and strategies in human-ai co-creation through the lens of agency: A scoping review of the top-tier hci literature},
  author={Zhang, Shuning and Wang, Hui and Yi, Xin},
  journal={Proceedings of the ACM on Human-Computer Interaction},
  volume={9},
  number={7},
  pages={1--43},
  year={2025},
  publisher={ACM New York, NY, USA}
}

@article{Promptomatix2025murthy,
  title={Promptomatix: an automatic prompt optimization framework for large language models},
  author={Murthy, Rithesh and Zhu, Ming and Yang, Liangwei and Qiu, Jielin and Tan, Juntao and Heinecke, Shelby and Xiong, Caiming and Savarese, Silvio and Wang, Huan},
  journal={arXiv preprint arXiv:2507.14241},
  year={2025}
}

@inproceedings{Interaction-AugmentedInstruction2026shen,
  title={Interaction-Augmented Instruction: Modeling the Synergy of Prompts and Interactions in Human-GenAI Collaboration},
  author={Shen, Leixian and Wang, Yifang and Qu, Huamin and Xie, Xing and Li, Haotian},
  booktitle={Proceedings of the 2026 CHI Conference on Human Factors in Computing Systems},
  pages={1--21},
  year={2026}
}

@inproceedings{IntentFlow2025kim,
  title={IntentFlow: Investigating Fluid Dynamics of Intent Communication in Generative AI},
  author={Kim, Yoonsu and Son, Kihoon and Kim, Seoyoung and Chin, Brandon and Kim, Juho},
  booktitle={Proceedings of the 2026 Designing Interactive Systems Conference},
  pages={3804--3837},
  year={2026}
}

@inproceedings{VariedScaffolding2024dhillon,
  title={Shaping human-AI collaboration: Varied scaffolding levels in co-writing with language models},
  author={Dhillon, Paramveer S and Molaei, Somayeh and Li, Jiaqi and Golub, Maximilian and Zheng, Shaochun and Robert, Lionel Peter},
  booktitle={Proceedings of the 2024 CHI conference on human factors in computing systems},
  pages={1--18},
  year={2024}
}

@inproceedings{BridgingGulf2024subramonyam,
  title={Bridging the gulf of envisioning: Cognitive challenges in prompt based interactions with LLMs},
  author={Subramonyam, Hari and Pea, Roy and Pondoc, Christopher and Agrawala, Maneesh and Seifert, Colleen},
  booktitle={Proceedings of the 2024 CHI Conference on Human Factors in Computing Systems},
  pages={1--19},
  year={2024}
}

@inproceedings{Johnny2023zamfirescu,
  title={Why Johnny can’t prompt: how non-AI experts try (and fail) to design LLM prompts},
  author={Zamfirescu-Pereira, J Diego and Wong, Richmond Y and Hartmann, Bjoern and Yang, Qian},
  booktitle={Proceedings of the 2023 CHI conference on human factors in computing systems},
  pages={1--21},
  year={2023}
}
